\pdfoutput=1
\PassOptionsToPackage{table}{xcolor}
\newif\ifacmformat
\acmformattrue

\documentclass[sigconf,nonacm]{acmart}
\definecolor{HaloNavy}{HTML}{1E3A5F}   
\definecolor{HaloCoral}{HTML}{C84B31}  
\definecolor{HaloSlate}{HTML}{4A5568}  
\definecolor{HaloTint}{HTML}{F4F6F9}   
\definecolor{HaloNavyTint}{HTML}{A5B0BF}
\colorlet{TextInk}{HaloNavy}

\colorlet{PinBlue}{HaloNavy}
\colorlet{ExactGreen}{HaloNavy}
\colorlet{HaloE}{HaloNavyTint}
\colorlet{HaloQ}{HaloSlate}
\colorlet{FailRed}{HaloCoral}
\colorlet{RefSky}{HaloTint}
\colorlet{ChangedYellow}{HaloTint}

\graphicspath{{../figures/out/}{figures/}}
\usepackage{placeins}
\usepackage{tabularx,array}

\usepackage{tikz}
\usetikzlibrary{arrows.meta,positioning,fit,backgrounds,calc,decorations.pathreplacing,patterns}

\newcommand{\Nnext}{\mbox{576,073}}
\newcommand{\Lnext}{\mbox{209,202,719}}

\newcommand{\NqW}{1000}
\newcommand{\NqTe}{300}

\newcommand{\RhoQb}{16}
\newcommand{\RhoQa}{31}
\newcommand{\RhoEb}{48}
\newcommand{\RhoEa}{36}

\newcommand{\DiamondCommitBreak}{\texttt{6dc57174}\allowbreak \texttt{369ba131}\allowbreak \texttt{d35a21db}\allowbreak \texttt{9735a48a}\allowbreak \texttt{c01e6610}}

\newcommand{\MinScore}{40}
\newcommand{\KLimit}{0}
\newcommand{\BlockParam}{2.0}
\newcommand{\CompStats}{1}
\newcommand{\Nthreads}{2}

\newcommand{\AlgoSwitch}{0}

\newcommand{\ThetaFields}{\texttt{qseqid}, \texttt{sseqid}, \texttt{pident}, \texttt{length}, \texttt{mismatch}, \texttt{gapopen}, \texttt{qstart}, \texttt{qend}, \texttt{sstart}, \texttt{send}, \texttt{evalue}, \texttt{bitscore}}
\newcommand{\SiiiQfourd}{0}

\newcommand{\SiiiQtwod}{14}

\newcommand{\SiiiQthreed}{0}

\newcommand{\SiiiQsixDumps}{48}

\newcommand{\SiiiQsevend}{0}
\newcommand{\SiiiQsevenSplice}{87}

\newcommand{\SiiiSampleN}{\mbox{5,153,834}}
\newcommand{\SiiiSampleL}{\mbox{1,590,332,395}}

\newcommand{\SiiiRmD}{0.43}
\newcommand{\SiiiRmThree}{0.432}

\newcommand{\SiiiDiscD}{0.684}
\newcommand{\SiiiReplayD}{0.737}
\newcommand{\SiiiHaloD}{0.00124}
\newcommand{\SiiiBookD}{0.0723}

\newcommand{\EvLambdaThree}{0.993}

\newcommand{\EvQRankOff}{0}
\newcommand{\VtwoRte}{2.193}
\newcommand{\VtwoRteWall}{1.568}
\newcommand{\VtwoRw}{2.280}
\newcommand{\VtwoRwWall}{1.618}

\newcommand{\VtwoTeSmed}{50.134}

\newcommand{\VtwoTeUmed}{22.862}

\newcommand{\VtwoWSmed}{52.357}

\newcommand{\VtwoWUmed}{22.962}

\newcommand{\VtwoTeSzero}{49.297}
\newcommand{\VtwoTeSone}{49.298}
\newcommand{\VtwoTeStwo}{50.134}
\newcommand{\VtwoTeSthree}{50.174}
\newcommand{\VtwoTeSfour}{50.481}
\newcommand{\VtwoTeUzero}{20.783}
\newcommand{\VtwoTeUone}{21.281}
\newcommand{\VtwoTeUtwo}{22.926}
\newcommand{\VtwoTeUthree}{22.862}
\newcommand{\VtwoTeUfour}{22.925}
\newcommand{\VtwoWSzero}{53.077}
\newcommand{\VtwoWSone}{52.644}
\newcommand{\VtwoWStwo}{52.004}
\newcommand{\VtwoWSthree}{52.081}
\newcommand{\VtwoWSfour}{52.357}
\newcommand{\VtwoWUzero}{24.060}
\newcommand{\VtwoWUone}{23.879}
\newcommand{\VtwoWUtwo}{22.028}
\newcommand{\VtwoWUthree}{22.399}
\newcommand{\VtwoWUfour}{22.962}
\newcommand{\VtwoWitnessDrop}{1}
\newcommand{\VtwoD}{0}
\newcommand{\RSwiss}{5}
\newcommand{\REight}{3}
\newcommand{\Dzero}{0}
\DeclareRobustCommand{\Lstar}{\ensuremath{10^{10}}}
\newcommand{\PassRtwo}{1.5}
\newcommand{\StallMul}{10}
\newcommand{\StallSlack}{60}
\newcommand{\VtwoRteShort}{2.19}
\newcommand{\VtwoRwShort}{2.28}
\newcommand{\EeightCpuPct}{25.0}
\newcommand{\EeightR}{1.33}
\newcommand{\EeightRwall}{1.01}
\newcommand{\EeightSmin}{2159.807}
\newcommand{\EeightSmax}{2193.437}
\newcommand{\EeightUmin}{1576.029}
\newcommand{\EeightUmax}{1662.243}
\newcommand{\EeightScz}{2159.807}
\newcommand{\EeightSco}{2178.629}
\newcommand{\EeightSct}{2193.437}
\newcommand{\EeightSwz}{1146.417}
\newcommand{\EeightSwo}{1158.785}
\newcommand{\EeightSwt}{1167.576}
\newcommand{\EeightUcz}{1633.756}
\newcommand{\EeightUco}{1576.029}
\newcommand{\EeightUct}{1662.243}
\newcommand{\EeightUwz}{1149.684}
\newcommand{\EeightUwo}{1092.490}
\newcommand{\EeightUwt}{1177.088}
\newcommand{\EeightSez}{2060.069}

\newcommand{\EeightSewz}{1079.905}

\newcommand{\EeightDiz}{898.299}

\newcommand{\EeightDiwz}{454.892}

\newcommand{\EeightMbz}{99.739}
\newcommand{\EeightMbwz}{66.512}
\newcommand{\EeightUMbz}{101.616}
\newcommand{\EeightUMbwz}{68.362}
\newcommand{\EeightUSelz}{56.707}
\newcommand{\EeightUSelwz}{56.985}
\newcommand{\EeightUMdz}{23.974}
\newcommand{\EeightUMdwz}{13.633}
\newcommand{\EeightUFbz}{287.413}
\newcommand{\EeightUFbwz}{288.741}
\newcommand{\EeightUInsz}{263.655}
\newcommand{\EeightUInswz}{264.965}
\newcommand{\EeightUBkz}{2.091}
\newcommand{\EeightUBkwz}{2.105}
\newcommand{\EeightMbSec}{100}
\newcommand{\EeightUMbSec}{102}

\newcommand{\EeightMdSec}{24}
\newcommand{\EeightDiSec}{898}

\newcommand{\EeightSzeroSec}{2160}

\newcommand{\EeightDiwSec}{455}
\newcommand{\EeightStockCw}{1.88}
\newcommand{\EeightUpdateCw}{1.42}
\newcommand{\EeightScoSec}{2179}
\newcommand{\EeightSwoSec}{1159}
\newcommand{\EeightUczSec}{1634}
\newcommand{\EeightUwzSec}{1150}
\newcommand{\TeMbZSec}{13}
\newcommand{\TeSzeroSec}{49}
\newcommand{\TeUMbZSec}{14}
\newcommand{\TeUzeroSec}{21}
\newcommand{\WMbZSec}{14}
\newcommand{\WSzeroSec}{53}
\newcommand{\WUMbZSec}{14}
\newcommand{\WUzeroSec}{24}
\newcommand{\EvLambdaPct}{99.3}
\newcommand{\EeightStockPeak}{\mbox{100,348,764,160}}
\newcommand{\EeightUpdatePeak}{\mbox{116,046,942,208}}
\newcommand{\EeightKeepD}{\mbox{11,948,798}}
\newcommand{\EeightDropD}{1337}
\newcommand{\EeightRelL}{\mbox{73,677,316}}
\newcommand{\EeightRelO}{\mbox{21,182}}
\newcommand{\EeightReqEarly}{\mbox{50,484}}
\newcommand{\EeightReqMid}{\mbox{84,383}}
\newcommand{\EeightProbeMb}{\mbox{160,000}}
\newcommand{\EeightReq}{\mbox{144,813}}

\newcommand{\UniRefSlot}{On the UniRef50 sample the second design is exact and ordered on every repetition, with \(R_2=\EeightR\) (stock CPU \(\EeightSmin\) to \(\EeightSmax\), update CPU \(\EeightUmin\) to \(\EeightUmax\)) and \(R_2^{\mathrm{wall}}=\EeightRwall\), and it is not a pass against \(\PassRtwo\).}
\newcommand{\DiamondVer}{2.2.5}
\newcommand{\NodeCores}{64}
\newcommand{\NodeMem}{\mbox{256,000}}
\newcommand{\CutBits}{75.9}
\newcommand{\OrdOldPct}{27.2}
\newcommand{\OrdOldLen}{268}
\newcommand{\OrdOldQb}{392}
\newcommand{\OrdOldQe}{652}
\newcommand{\OrdOldSb}{2}
\newcommand{\OrdOldSe}{259}
\newcommand{\OrdOldBits}{99.8}
\newcommand{\OrdNewPct}{30.9}
\newcommand{\OrdNewLen}{246}
\newcommand{\OrdNewQb}{40}
\newcommand{\OrdNewQe}{282}
\newcommand{\OrdNewSb}{4}
\newcommand{\OrdNewSe}{246}
\newcommand{\OrdNewBits}{148}
\newcommand{\PredFull}{0.911008}
\newcommand{\PredSample}{0.9157}
\newcommand{\LamOne}{1}
\newcommand{\EeightAppSigLam}{0.557519}
\newcommand{\EeightAppSigW}{\mbox{2,011,493}}
\newcommand{\EeightNew}{\mbox{612,883}}
\newcommand{\EeightSeq}{1}
\newcommand{\EeightHead}{\mbox{500,446}}
\newcommand{\HeadStayE}{\mbox{123,577}}
\newcommand{\HeadStayS}{27}
\newcommand{\KappaOld}{0.9728}
\newcommand{\LineOnT}{0.280}
\newcommand{\EeightAppSigWo}{\mbox{898,163}}
\newcommand{\EeightAppSeqLam}{0.309146}
\newcommand{\EeightAppSeqW}{\mbox{1,125,688}}
\newcommand{\EeightAppSeqWo}{\mbox{512,804}}
\newcommand{\EeightAccW}{\mbox{5,153,834}}

\newcommand{\EeightAccSeqWo}{\mbox{4,540,950}}
\newcommand{\SwAppSigLam}{0.030927}

\newcommand{\SwNew}{332}
\newcommand{\SwSeq}{20}
\newcommand{\SwHead}{1375}
\newcommand{\SwRen}{2493}

\newcommand{\SwAppSeqLam}{0.025188}
\newcommand{\SwAppSeqW}{7145}
\newcommand{\SwAppSeqWo}{4300}

\newcommand{\SwAccSeqLam}{0.998509}
\newcommand{\SwAccSeqWo}{\mbox{570,266}}
\newcommand{\SwAccSeqW}{\mbox{573,111}}
\newcommand{\CmpPairs}{\mbox{31,110}}
\newcommand{\CmpDoubleV}{0}
\newcommand{\CmpPrintedV}{243}
\newcommand{\CmpCi}{\mbox{21,352}}
\newcommand{\CmpCii}{9001}
\newcommand{\CmpCiii}{757}
\newcommand{\QtwoBa}{75.9}
\newcommand{\QtwoBb}{50.1}
\newcommand{\QtwoBc}{40.8}
\newcommand{\QtwoBd}{50.8}
\newcommand{\QtwoBe}{40.4}
\newcommand{\QtwoBf}{49.3}
\newcommand{\QtwoBg}{50.8}
\newcommand{\QtwoBh}{40.4}
\newcommand{\QtwoBi}{40.4}
\newcommand{\QtwoBj}{52.8}
\newcommand{\QtwoBk}{95.9}
\newcommand{\QtwoBl}{52.0}
\newcommand{\QtwoBm}{41.2}
\newcommand{\QtwoBn}{40.8}
\newcommand{\WitSeed}{12}
\newcommand{\WitGapOpen}{11}
\newcommand{\WitGapExt}{1}
\newcommand{\WitUA}{42}
\newcommand{\WitUB}{49}
\newcommand{\WitUC}{41}
\newcommand{\WitUNeigh}{96}
\newcommand{\WitRawR}{97}
\newcommand{\WitRawL}{95}
\newcommand{\WitCutBits}{25}
\newcommand{\WitCutRaw}{53}
\newcommand{\WitQLen}{53}
\newcommand{\SeedLen}{12}
\newcommand{\CtlKeepTe}{155}
\newcommand{\CtlKeepW}{536}
\newcommand{\CtlRelTe}{\mbox{61,956}}
\newcommand{\CtlRelW}{\mbox{208,450}}
\newcommand{\ReprintTe}{\mbox{31,386}}
\newcommand{\ReprintW}{\mbox{107,110}}
\newcommand{\NbBits}{71.6}

\newcommand{\RevPkg}{2}
\newcommand{\RevAone}{1}
\newcommand{\RevAtwo}{4}
\newcommand{\RevZero}{0}
\newcommand{\TeMbZ}{13.444}\newcommand{\TeMbO}{13.488}\newcommand{\TeMbT}{14.098}\newcommand{\TeMbH}{14.050}\newcommand{\TeMbF}{14.240}
\newcommand{\TeSeZ}{35.853}\newcommand{\TeSeO}{35.809}\newcommand{\TeSeT}{36.036}\newcommand{\TeSeH}{36.125}\newcommand{\TeSeF}{36.241}
\newcommand{\TeUMbZ}{13.509}\newcommand{\TeUMbO}{13.479}\newcommand{\TeUMbT}{14.127}\newcommand{\TeUMbH}{14.189}\newcommand{\TeUMbF}{14.026}
\newcommand{\TeUSelZ}{5.264}\newcommand{\TeUSelO}{5.637}\newcommand{\TeUSelT}{6.546}\newcommand{\TeUSelH}{6.389}\newcommand{\TeUSelF}{6.508}
\newcommand{\TeUMdZ}{0.266}\newcommand{\TeUMdO}{0.268}\newcommand{\TeUMdT}{0.268}\newcommand{\TeUMdH}{0.267}\newcommand{\TeUMdF}{0.267}
\newcommand{\TeUDiZ}{0.977}\newcommand{\TeUDiO}{0.996}\newcommand{\TeUDiT}{0.998}\newcommand{\TeUDiH}{1.017}\newcommand{\TeUDiF}{1.020}
\newcommand{\TeUFbZ}{0.165}\newcommand{\TeUFbO}{0.176}\newcommand{\TeUFbT}{0.184}\newcommand{\TeUFbH}{0.189}\newcommand{\TeUFbF}{0.200}
\newcommand{\TeUInZ}{0.601}\newcommand{\TeUInO}{0.724}\newcommand{\TeUInT}{0.803}\newcommand{\TeUInH}{0.809}\newcommand{\TeUInF}{0.903}
\newcommand{\TeUBkZ}{0.001}\newcommand{\TeUBkO}{0.001}\newcommand{\TeUBkT}{0.001}\newcommand{\TeUBkH}{0.001}\newcommand{\TeUBkF}{0.002}
\newcommand{\WMbZ}{14.249}\newcommand{\WMbO}{13.954}\newcommand{\WMbT}{13.650}\newcommand{\WMbH}{13.539}\newcommand{\WMbF}{13.851}
\newcommand{\WSeZ}{38.829}\newcommand{\WSeO}{38.690}\newcommand{\WSeT}{38.354}\newcommand{\WSeH}{38.542}\newcommand{\WSeF}{38.505}
\newcommand{\WUMbZ}{13.958}\newcommand{\WUMbO}{14.033}\newcommand{\WUMbT}{13.529}\newcommand{\WUMbH}{13.624}\newcommand{\WUMbF}{13.607}
\newcommand{\WUSelZ}{6.929}\newcommand{\WUSelO}{6.705}\newcommand{\WUSelT}{5.611}\newcommand{\WUSelH}{5.692}\newcommand{\WUSelF}{6.361}
\newcommand{\WUMdZ}{0.266}\newcommand{\WUMdO}{0.274}\newcommand{\WUMdT}{0.262}\newcommand{\WUMdH}{0.262}\newcommand{\WUMdF}{0.262}
\newcommand{\WUDiZ}{1.175}\newcommand{\WUDiO}{1.185}\newcommand{\WUDiT}{1.141}\newcommand{\WUDiH}{1.105}\newcommand{\WUDiF}{1.161}
\newcommand{\WUFbZ}{0.460}\newcommand{\WUFbO}{0.466}\newcommand{\WUFbT}{0.415}\newcommand{\WUFbH}{0.477}\newcommand{\WUFbF}{0.429}
\newcommand{\WUInZ}{1.268}\newcommand{\WUInO}{1.213}\newcommand{\WUInT}{1.067}\newcommand{\WUInH}{1.235}\newcommand{\WUInF}{1.139}
\newcommand{\WUBkZ}{0.004}\newcommand{\WUBkO}{0.004}\newcommand{\WUBkT}{0.003}\newcommand{\WUBkH}{0.004}\newcommand{\WUBkF}{0.003}

\newcommand{\sys}{DiaRef}

\AtBeginDocument{\renewcommand{\shortauthors}{Terranova and Zhang}}
\AtEndDocument{\nobalance}

\begin{document}

\title{DiaRef: exact and incremental DIAMOND searches across reference releases}

\author{Joshua Terranova}
\affiliation{%
  \institution{Thomas Lord Department of Computer Science}
  \institution{University of Southern California}
  \city{Los Angeles}
  \state{CA}
  \country{USA}
}
\email{jjt\_373@usc.edu}
\author{Jiapeng Zhang}
\affiliation{%
  \institution{Thomas Lord Department of Computer Science}
  \institution{University of Southern California}
  \city{Los Angeles}
  \state{CA}
  \country{USA}
}
\email{jiapengz@usc.edu}

\begin{abstract}
Laboratories keep DIAMOND search results against protein reference databases and must refresh them at every release.
Updating the old results is cheaper than searching again, but the obvious shortcuts give silently different output: on a one-in-eight sample of UniRef50, keeping the old results changes 11,948,798 of 37,040,045 output lines, and using the new release's own database size changes 73,677,316.
We present DiaRef, an incremental update whose output is identical, byte for byte and in order, to a full re-search, using the unmodified DIAMOND binary.
It rests on three conditions the user accepts: a reference that keeps old records in place and appends new ones, a fixed database size for E-values, and an order-preserving insert of new hits.
Every repetition at both scales was byte-identical.
On Swiss-Prot a full re-search takes 2.19 to 2.28 times the update's CPU time.
On the UniRef50 sample the update uses 25\% less CPU time, with no wall-clock gain and higher peak memory, below the 1.5$\times$ target set in advance.
Hypotheses, pass rules and controls were registered before the runs, and every amendment and shortfall is reported.

\end{abstract}


\maketitle
\gdef\shortauthors{Terranova and Zhang}

\section{Introduction}
\label{sec:intro}

A laboratory keeps the hits from a DIAMOND search of a protein query file against a reference database.
The next release changes some records and leaves most of them in place.
DIAMOND does not offer a command that refreshes the saved hit file, so the laboratory either searches again or trusts a shortcut.
Searching again is the file DiaRef is built to match.
The shortcuts are not that file.

An E-value is the surprise DIAMOND prints for a hit, and it depends on how large a database the command claims to have searched.
Keeping the old hit file changes \EeightKeepD{} lines on a one-in-eight sample of UniRef50.
Using the new release's own database size, instead of one fixed size, changes \EeightRelL{} lines.
Neither file is the file a fresh search prints, and neither warning is printed with the difference.
Figure~\ref{fig:shortcuts} (Section~\ref{sec:sample}) shows every shortcut.
Two further shortcuts leave the number of lines unchanged and still put the lines in a different order.

\begin{figure}[t]
\centering
\begin{tikzpicture}[x=0.92cm,y=0.68cm,font=\scriptsize,
  box/.style={draw, align=center, inner sep=2pt, fill=HaloTint},
  proc/.style={draw, align=center, inner sep=2pt, fill=HaloNavy!12},
  arr/.style={-{Stealth}}]
  \node[box] (oldref) at (0,4.6) {old reference};
  \node[box] (newref) at (2.7,4.6) {new reference};
  \node[box] (app) at (1.35,3.35) {append-order reference};
  \node[anchor=west, align=left] at (3.15,3.35) {order and size\\the update matches};
  \draw[arr] (oldref) -- (app);
  \draw[arr] (newref) -- (app);
  \node[proc] (win) at (0,2.0) {window database};
  \node[proc] (dia) at (2.7,2.0) {DIAMOND};
  \node[box] (qry) at (5.1,2.0) {query file};
  \draw[arr] (win) -- (dia);
  \draw[arr] (qry) -- (dia);
  \node[box] (oldhit) at (0,0.55) {old hit file};
  \node[box] (side) at (0,-0.45) {side file};
  \node[proc] (ins) at (2.7,0.15) {insert};
  \node[box] (out) at (5.1,0.15) {new hit file};
  \draw[arr] (dia) -- (ins);
  \draw[arr] (oldhit) -- (ins);
  \draw[arr] (side) -- (ins);
  \draw[arr] (ins) -- (out);
\end{tikzpicture}
\Description{The append-order reference is built from the old and new references and is the file a full search uses. DIAMOND searches the query file against the window database only. The old hit file and the side file both feed the insert that writes the new hit file.}
\caption{Data flow of the update.
DIAMOND searches the query file against the window database only.
The append-order reference is the file whose order and database size, \(L^{*}=\Lstar\), the update matches.
The side file feeds the insert, together with the old hit file and DIAMOND's new hits.}
\label{fig:overview}
\end{figure}
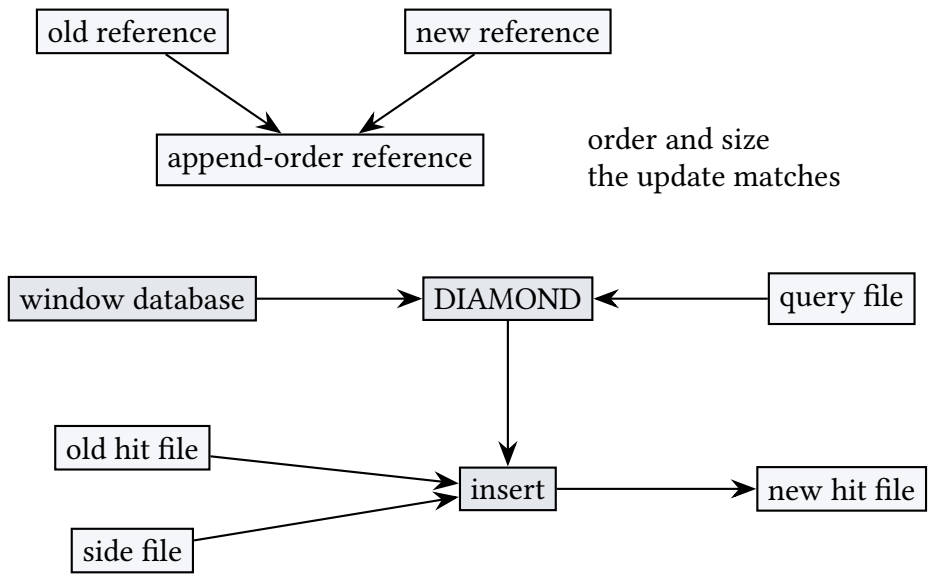

DiaRef prints the file a full re-search would have printed, byte for byte and in the same order, and it leaves the DIAMOND binary unmodified.
The user accepts three conditions.
The reference, written \(\pi_{\mathrm{app}}\), keeps every record that is still present, in the order it already had, and appends records that are new.
Every search, the full re-search included, passes one fixed database size to the E-value, \(L^{*}=\Lstar\) letters, rather than the number of letters in the release.
A new hit is inserted among the hits that were kept, by the key the full search would have used, and the kept hits are not sorted again.
Under those conditions the published file equals one uncut search.
That statement is Theorem~\ref{thm:exact}.
Figure~\ref{fig:overview} draws that path.

The measurement asks whether that file really matches, and what the match costs.
On Swiss-Prot a full re-search takes \VtwoRteShort{} to \VtwoRwShort{} times the update's CPU time, and every repetition matches.
On the UniRef50 sample every repetition matches as well.
The update there uses \EeightCpuPct{}\% less CPU time than the re-search, with no wall-clock gain and a higher peak memory, and the ratio of re-search CPU time to update CPU time is \EeightR{}, below the \PassRtwo{} line fixed before the run.
An earlier design searches the window that the release's own order creates.
On the same sample it is exact, and slower than searching again: re-search CPU time divided by update CPU time is \(R=\SiiiRmD\).
The hypotheses, the pass rule, and the controls were registered before any of these runs.

The paper contributes four things.
\begin{enumerate}
\item A method and a proof: an unmodified DIAMOND binary publishes the bytes of a full re-search when the user accepts the three conditions above.
\item Exactness at both scales, together with the controls that show which shortcuts change the file.
\item The measured cost, including where it falls short: less CPU time on the sample, no wall-clock gain, higher peak memory, and a ratio below \PassRtwo{}.
\item The registered evaluation itself, amendments included, so a failed attempt stays in the paper.
\end{enumerate}

\section{Problem and distance}
\label{sec:problem}

The object is one hit file, not a score and not a set of accessions.
Two files can share every accession and still differ as files, because a line can move, split, or change an endpoint.
The distance \(d\) is the number of lines present in one file and not the other, counted as a multiset.
Ordered equality is byte equality, including the final newline.
A method is exact on a pair when \(d=\Dzero\) and the files are ordered-equal.

What is already exact is a search whose command does not read past the record it is scoring.
Terranova and Zhang pin the database size and replay candidates for tools with that property, and they refuse DIAMOND in the settings they tested~\cite{tare}.
The refusal is the starting point here.
DIAMOND's block parameter changes which lines are printed, and the order of records in the reference file changes which neighbor a letter window can see.
A published file therefore depends on the cut and on release order.
The distance \(d\) is the measure of that dependence.

Two recorded lines are enough to see both dependences.
Under the default command on the UniRef50 sample, the multi-block search prints a hit of \texttt{NP\_001152862.1} on \texttt{UniRef50\_A0A1E3B2V8} at \CutBits{} bits, and the single-block search prints no line for that pair.
That line is one of the \SiiiQtwod{} lines present in only one of the two cuts.
Release order moves a different block.
Query \texttt{NP\_001333604.1} against \texttt{UniRef50\_A0A087SW95}, beside the older release's neighbors, is one alignment at \OrdOldBits{} bits, identity \OrdOldPct{}\% over \OrdOldLen{} letters, query \OrdOldQb--\OrdOldQe{} and subject \OrdOldSb--\OrdOldSe{}.
Beside the newer release's neighbors the same subject is a different alignment, \OrdNewBits{} bits, identity \OrdNewPct{}\% over \OrdNewLen{} letters, query \OrdNewQb--\OrdNewQe{} and subject \OrdNewSb--\OrdNewSe{}.
Both append-order triples of that subject print the \OrdOldBits{}-bit alignment and not the \OrdNewBits{}-bit alignment.
The E-values of those earlier searches are not the pinned values.
The alignment columns and the bit scores are the ones the two full files printed.

An incremental method has two files to match.
One is the stock search, the full re-search of the new release under the admitted command.
The other is the file the method publishes from the old hit file plus a search of a subset.
Exactness is \(d=\Dzero\) and ordered equality between those two files.

Speed is a second report.
On the first design the ratio \(R\) is stock cost divided by update cost, the same direction as \(R_2\), and the pass line is \(\PassRtwo\).
A result with \(d=\Dzero\), ordered equality, and \(R<\PassRtwo\) is recorded as exact, not faster, and is not rerun.
On the second design the ratio is the median over repetitions, defined in Section~\ref{sec:eval}.

\section{Model and Theorem~\ref{thm:exact}}
\label{sec:model}

Under assumptions A1--A4 the published file equals one uncut search as ordered bytes.
That is Theorem~\ref{thm:exact}, stated after the command and the order it assumes.
The admitted command is \(\theta^{*}_{\mathrm{nr}}\).
In full it is \texttt{blastp}, minimum score \MinScore, \texttt{-k}~\KLimit, motif masking off, block parameter \BlockParam, composition statistics \CompStats, \Nthreads{} threads, output fields \ThetaFields, \texttt{--no-ranking}, and \texttt{--algo}~\AlgoSwitch.
The second design adds \texttt{--dbsize} \(L^{*}\) on every search, including the uncut run.
\(\theta_{\mathrm{nr}}\) is that command without \texttt{--algo}~\AlgoSwitch.
The default command used for the cut example omits both \texttt{--no-ranking} and \texttt{--algo}.

The letter radii are read from DIAMOND \DiamondVer{} at commit \DiamondCommitBreak.
A seed on the query can see \RhoQb{} letters before the seed, and the check of a hit loads \RhoQa{} letters.
On the reference the ungapped window is \RhoEb{} letters, and a span-\SeedLen{} seed at the last legal start scores \RhoEa{} letters past the last residue.
The 67-letter figure is a transpose tile, not a scored radius.
A wide tile loads 16 subject letters on SSE and 32 on AVX2 even when the remaining query is shorter, and those extra lanes are not scored.
A letter more than \RhoEa{} past the end of the subject can be loaded and cannot change a printed field.
The source files and line numbers are in Appendix~\ref{app:artifact}.
Figure~\ref{fig:geometry} is that window.

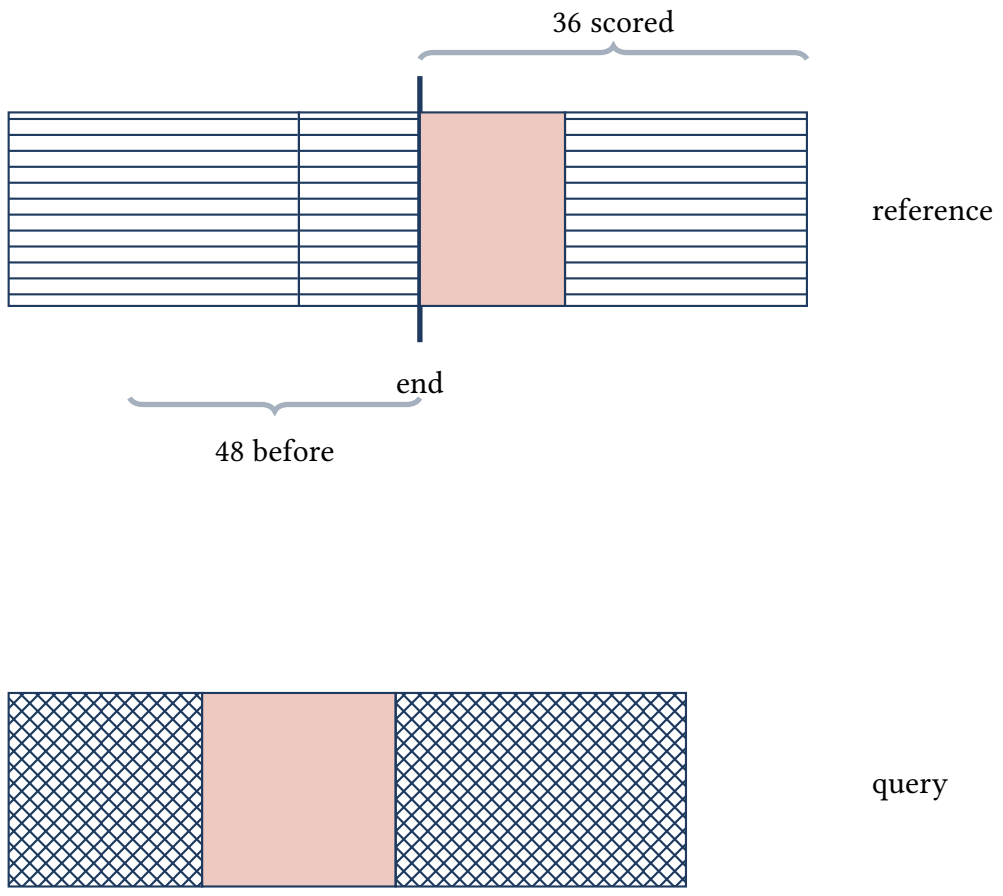
\begin{figure}[t]
\centering
\begin{tikzpicture}[x=0.16cm,y=0.16cm,font=\scriptsize]
  \draw[fill=HaloTint, pattern=horizontal lines, pattern color=HaloNavy, draw=HaloNavy] (0,28) rectangle (12,36);
  \draw[fill=HaloTint, pattern=horizontal lines, pattern color=HaloNavy, draw=HaloNavy] (12,28) rectangle (17,36);
  \draw[HaloNavy, line width=1pt] (17,26.5) -- (17,37.5);
  \node[anchor=north] at (17,26) {end};
  \draw[fill=HaloCoral!30, draw=HaloNavy] (17,28) rectangle (23,36);
  \draw[fill=HaloTint, pattern=horizontal lines, pattern color=HaloNavy, draw=HaloNavy] (23,28) rectangle (33,36);
  \draw[HaloNavyTint, line width=1pt, decorate, decoration={brace, amplitude=2.5pt, mirror}] (5,24.2) -- (17,24.2);
  \node[anchor=north] at (11,23.2) {\RhoEb{} before};
  \draw[HaloNavyTint, line width=1pt, decorate, decoration={brace, amplitude=2.5pt}] (17,38.2) -- (33,38.2);
  \node[anchor=south] at (25,38.6) {\RhoEa{} scored};
  \node[anchor=west] at (35,32) {reference};
  \draw[fill=HaloSlate, pattern=crosshatch, pattern color=HaloNavy, draw=HaloNavy] (0,4) rectangle (8,12);
  \draw[fill=HaloCoral!30, draw=HaloNavy] (8,4) rectangle (16,12);
  \draw[fill=HaloSlate, pattern=crosshatch, pattern color=HaloNavy, draw=HaloNavy] (16,4) rectangle (28,12);
  \node[anchor=west] at (35,8) {query};
\end{tikzpicture}
\Description{A reference window of 48 letters before the seed end and 36 scored letters after it, and a query window beside the seed.}
\caption{Letter windows read from the DIAMOND source.
The reference extent is \((\RhoEb,\RhoEa)\).
The query extent is \((\RhoQb,\RhoQa)\).
The scored subject span stops at \RhoEa{} letters past the last residue. The longer transpose load does not enter the score.}
\label{fig:geometry}
\end{figure}

The pin in the second design is not the letter count of the release.
It is the constant \(L^{*}=\Lstar\), passed as \texttt{--dbsize} on every search, including the uncut reference run.
An E-value is therefore relative to \(L^{*}\).
It does not move when the release gains or loses letters.
The user who needs the release's own letter count is outside the theorem.

\(\pi_{\mathrm{app}}(E_1\mid E_0)\) keeps every record that appears in both releases, in the order of \(E_0\), and then appends accessions that are only in \(E_1\), sorted by accession.
Retained records keep their relative order.
New accessions receive larger indexes than every retained record.

\(T\) is the sequence window \(W^{\mathrm{seq}}\) together with the records removed from \(E_0\).
\(W^{\mathrm{seq}}\) is the selection at \((\RhoEb,\RhoEa)\) after a header-only change is put back.
The halo \(H\) is the letter neighborhood of that window at the same radii.
Discovery searches \(W^{\mathrm{seq}}\cup H\) and keeps a line only when the subject is in \(W^{\mathrm{seq}}\).
\(G^{*}\) is the set of queries whose sequence changed or whose \((\RhoQb,\RhoQa)\) window changed.

\subsection{Assumptions}

\begin{description}
\item[A1.] Every search uses \(\theta^{*}_{\mathrm{nr}}\) with \texttt{--dbsize} \(L^{*}\), ranking off, and no target cap. Frequency masking is not compiled into the binary. Without the pin, the E-value bytes follow the release letter count, and a copied block is no longer the uncut block.
\item[A2.] The reference database is \(\pi_{\mathrm{app}}(E_1)\), and subject indexes are positions in that order. Without that order, sorting by accession puts the sequence window over the whole UniRef50 sample (Table~\ref{tab:windows}).
\item[A3.] For a query outside \(G^{*}\), publication removes blocks whose subject is in \(T\) and inserts discovery blocks for subjects in \(W^{\mathrm{seq}}\) by the key \((e,-S,\mathrm{oid})\). The kept blocks stay in their existing order. A key that is not strictly placed is not inserted. Without that key, the printed E-value orders \CmpPrintedV{} of \CmpPairs{} adjacent pairs that the double key does not reorder.
\item[A4.] A query in \(G^{*}\), or a query whose kept keys are not in order, or a query whose new key is not unique, is replaced by one uncut search of the whole query file against \(\pi_{\mathrm{app}}(E_1)\). Without the whole file, a query can be searched apart from the successor that changes its block.
\end{description}

\begin{theorem}
\label{thm:exact}
Under A1--A4, the published file equals the uncut file \(\mathrm{Out}^{*}(Q,\pi_{\mathrm{app}}(E_1))\) as ordered bytes.
\end{theorem}

Appendix~\ref{app:proof} is the proof.
The sketch is this.
Both the copied file and the uncut search read the whole query file at \(L^{*}\), so a successor of the query is present on both sides.
A subject outside \(T\) is copied as bytes: its sequence and its \((\RhoEb,\RhoEa)\) window are unchanged, and the pin is the same, so the twelve fields do not move.
A subject in \(W^{\mathrm{seq}}\) is deleted and the discovery block is written immediately before the first kept block with a greater key.
The key is \((e,-S,\mathrm{oid})\), with \(e=f(S,|q|,|s|,L^{*})\) the E-value DIAMOND computes, and it is total because subject indexes are unique.
The uncut run orders subjects by that same key, so the inserted block lands where that run puts it.
An empty edit copies the old bytes and searches nothing.

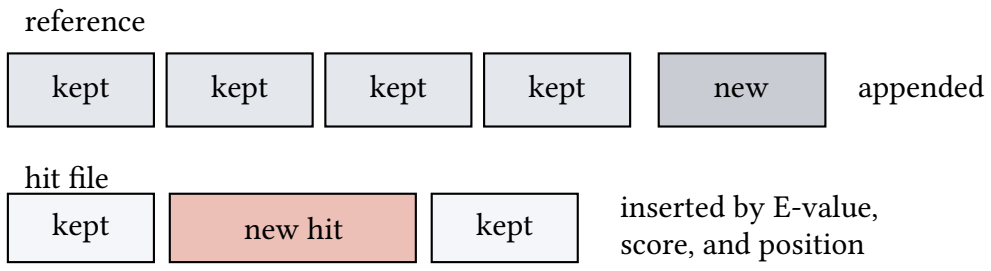
\begin{figure}[t]
\centering
\begin{tikzpicture}[x=1.05cm,y=0.78cm,font=\scriptsize]
  \node[anchor=west] at (0,2.05) {reference};
  \foreach \i in {0,1,2,3} {
    \draw[fill=HaloNavy!12] (\i,1.15) rectangle ++(0.92,0.62);
    \node at (\i+0.46,1.46) {kept};
  }
  \draw[fill=HaloSlate!30] (4.1,1.15) rectangle ++(1.05,0.62);
  \node at (4.62,1.46) {new};
  \node[anchor=west] at (5.25,1.46) {appended};
  \node[anchor=west] at (0,0.72) {hit file};
  \draw[fill=HaloTint] (0,0) rectangle ++(0.92,0.58);
  \node at (0.46,0.29) {kept};
  \draw[fill=HaloCoral!35] (1.02,0) rectangle ++(1.55,0.58);
  \node at (1.8,0.29) {new hit};
  \draw[fill=HaloTint] (2.67,0) rectangle ++(0.92,0.58);
  \node at (3.13,0.29) {kept};
  \node[anchor=west, align=left] at (3.75,0.29) {inserted by E-value,\\score, and position};
\end{tikzpicture}
\Description{Retained reference records stay in their previous order and the new record is appended. In the hit file a new hit is inserted by E-value, score, and position, and the kept hits stay in order.}
\caption{Append order, and an insert that does not reorder the hits that were kept.
\(L^{*}=\Lstar\) is the database size used for the E-value.}
\label{fig:insert}
\end{figure}

\section{First design, and why it is slow}
\label{sec:first}

The first design searches the changed window and replays the old hit file around that window.
On the UniRef50 sample the published file matches the stock file, and the design is slower than re-searching.
The recorded ratio of re-search CPU time to update CPU time is \(R=\SiiiRmThree\).
The distance is \(\SiiiQfourd\), the files are ordered, and \(R\) is below \(\PassRtwo\).
The measured reason is release order.
It puts \EvLambdaPct{}\% of the letters in the searched window, so a direct exact update re-searches almost the whole release.
The second design is the response to that finding.
Table~\ref{tab:q} is the registered campaign on that sample.

\begin{table*}[t]
\caption{Registered questions for the first design on the UniRef50 sample.
The prediction is the one written before the run. The outcome is the recorded verdict.}
\label{tab:q}
\small
\setlength{\tabcolsep}{3pt}
\begin{tabular}{@{}p{0.23\textwidth}p{0.29\textwidth}p{0.22\textwidth}p{0.20\textwidth}@{}}
\toprule
Question & Setup & Prediction & Outcome \\
\midrule
Q1. Partitioned search equals the uncut file & one partitioned search and one uncut search of the same command & distance \(\SiiiQfourd\) & distance \(\SiiiQfourd\), ordered \\
Q2. Does the cut change the default command? & ranking left on; a multi-block search against one block & none; report the distance & block distance \(\SiiiQtwod\); \SiiiQtwod{} lines are multi-block only \\
Q3. Sharded search against multiprocessing & the admitted command, sharded, against DIAMOND's own multiprocessing & distance \(\SiiiQthreed\) & distance \(\SiiiQthreed\), ordered \\
Q4. Is the update faster than \(1.5\)? & the update against a full re-search; \(R\) is re-search cost over update cost & distance \(\SiiiQfourd\) and \(R\ge\PassRtwo\) & distance \(\SiiiQfourd\), ordered, \(R=\SiiiRmThree\) \\
Q5. Unsafe commands refused before search & a command outside the admitted command & pass, no search & pass \\
Q6. BLAST volume at the smaller sample & volume prefixes on the smaller sample; the larger search is not run if it would leave the contract & distance \(\Dzero\) & \(\SiiiQsixDumps\) prefixes, no mismatch; the larger search refused \\
Q7. A changed query file & the full rule on a changed query file, beside a splice of two complete outputs & distance \(\SiiiQsevend\) on the full rule & distance \(\SiiiQsevend\); splice distance \(\SiiiQsevenSplice\) \\
\bottomrule
\end{tabular}
\end{table*}

\begin{table}[t]
\caption{The \SiiiQtwod{} lines present in the multi-block file and absent from the single-block file.
Each bitscore is the multi-block value. The single-block file has no line for that pair.}
\label{tab:cutlines}
\small
\begin{tabular}{@{}llr@{}}
\toprule
Query & Subject & Bits \\
\midrule
\texttt{NP\_001152862.1} & \texttt{A0A1E3B2V8} & \QtwoBa \\
\texttt{NP\_001152862.1} & \texttt{A0A1C7NXC9} & \QtwoBb \\
\texttt{NP\_001152862.1} & \texttt{A0A3D9HN72} & \QtwoBc \\
\texttt{XP\_047274644.1} & \texttt{A0A1C7NXC9} & \QtwoBd \\
\texttt{XP\_047274644.1} & \texttt{UPI001AEC7900} & \QtwoBe \\
\texttt{XP\_047274649.1} & \texttt{A0A1E3B2V8} & \QtwoBf \\
\texttt{XP\_047274649.1} & \texttt{A0A1C7NXC9} & \QtwoBg \\
\texttt{XP\_047274649.1} & \texttt{UPI001608B42F} & \QtwoBh \\
\texttt{XP\_047274649.1} & \texttt{UPI001AEC7900} & \QtwoBi \\
\texttt{NP\_001408199.1} & \texttt{A0A067M769} & \QtwoBj \\
\texttt{NP\_001303825.1} & \texttt{A0A2U8BRY6} & \QtwoBk \\
\texttt{NP\_001303825.1} & \texttt{A0A1C7NXC9} & \QtwoBl \\
\texttt{NP\_001303825.1} & \texttt{A0A936YM55} & \QtwoBm \\
\texttt{XP\_068076087.1} & \texttt{UPI003306D1A9} & \QtwoBn \\
\bottomrule
\end{tabular}
\end{table}

Table~\ref{tab:cutlines} is the cut example at line level.
The same comparison with ranking turned off has block distance \EvQRankOff.
Table~\ref{tab:q} keeps the recorded ratio.
The printed update terms are discovery \SiiiDiscD, replay \SiiiReplayD, the halo \SiiiHaloD, and bookkeeping \SiiiBookD.
Replay is the largest of those printed terms, which is the per-release letter count forcing old blocks to be searched again.

\begin{figure}[t]
\centering
\includegraphics{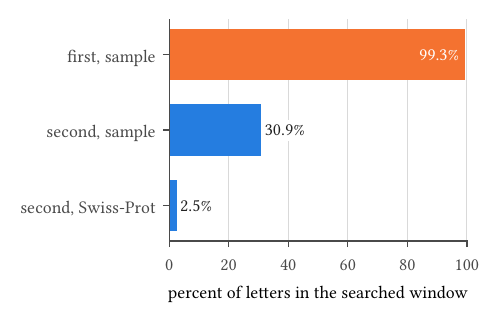}
\Description{Three bars: the share of letters the first design re-searches on the sample, and the share the second design re-searches on the sample and on Swiss-Prot.}
\caption{Release order makes the first design re-search almost every letter; append order does not.
Each bar is the share of letters in the searched window.
The counts are Table~\ref{tab:windows}.}
\label{fig:window}
\end{figure}

Table~\ref{tab:windows} separates the two orders.
Figure~\ref{fig:window} is the letter share.
Append order at the sequence rule keeps \(\lambda=\EeightAppSeqLam\).
Accession order covers the sample, so sorting the release by accession does not shrink the window.
The predecessor-change fraction on the full UniRef50 streams is \PredFull.
On the modulus-8 sample it is \PredSample.
Both fractions are counted in the release files.

The ratio is below the line because the searched set is almost the release.
A letter total taken from the release itself changes when the release changes, so an old block's E-value is no longer the E-value of the new search, and the block is replayed.

Q2 isolates a second effect.
Its block distance is \(\SiiiQtwod\), the same comparison with ranking turned off has block distance \(\EvQRankOff\), and those lines are DIAMOND's ranking step.
The admitted command leaves that step off.
The other rows of Table~\ref{tab:q} were fixed before the runs.
Q4 is the speed cell: the distance holds and \(R=\SiiiRmD\) falls short of \(\PassRtwo\), so the registered wording is exact, not faster.
Q7's splice, which mixes two complete outputs, has distance \(\SiiiQsevenSplice\).
The full rule does not use that splice.
It copies a block or replaces it, and it does not interleave two complete searches of the same query.

\section{Second design}
\label{sec:second}

The second design changes the reference run, not the binary.
The uncut file is one \(\theta^{*}_{\mathrm{nr}}\) search of the whole query file against \(\pi_{\mathrm{app}}(E_1)\) at \(L^{*}=\Lstar\).
Publication is the keep-order insert of Section~\ref{sec:model}.
Figure~\ref{fig:insert} is that order and that insert.

Publication for one query is the following.
\begin{enumerate}
\item If the query is in \(G^{*}\), or the kept keys are not in order, or the new key collides with a kept key, replace the query by one uncut search of the whole query file.
\item Otherwise delete every old block whose subject is in \(T\), and leave the remaining blocks in the order they already have.
\item Insert each discovery block for a subject in \(W^{\mathrm{seq}}\) immediately before the first kept block with a strictly greater key \((e,-S,\mathrm{oid})\), or at the end.
\item If \(T\) meets none of the old subjects and discovery prints no block, copy the old bytes and run no search.
\end{enumerate}
Replacing a whole query would throw away lines that did not change.
On the v1 UniRef50 stock, \(\kappa_{\mathrm{old}}=\KappaOld\) is the fraction of queries a whole-query replacement re-searches, and only \LineOnT{} of the lines lie on \(T\).
The insert recomputes the lines on \(T\) and keeps the others.
Of the \EeightHead{} header-only records on the sample, \HeadStayE{} stay in the sequence window because the letter window changed.
The other header-only records leave that window, because none of the twelve fields reads the header past the first token.
On Swiss-Prot, \HeadStayS{} of \SwHead{} header-only records stay for the same reason.
Renamed tokens stay: the printed subject id is the token.

Every one of those searches, including the uncut replacement, reads the whole query file.
A subset under the registered token is recorded and not searched.

The sidecar has one row per subject block, written with the bootstrap search and not recomputed in Python.
The fields are the query, the subject, the IEEE double \(e\), the raw score \(S\), the query length, and the subject length.
The \(\pi_{\mathrm{app}}\) index is the subject's position in the database being published, not a stored column.
The published file stays the twelve campaign columns.
A missing sidecar, a digest mismatch, or a block sequence that does not match the output is a refusal.

Table~\ref{tab:windows} is the reason \(\pi_{\mathrm{app}}\) is the reference order.
Accession order leaves almost every retained record inside the window on both pairs.
Append order does not.
Swiss-Prot also has \SwRen{} renamed tokens, which stay in the window because the printed subject id is the token.
The identity-hash rule, before headers are restored, is larger: \(\lambda=\EeightAppSigLam\) on the sample and \(\lambda=\SwAppSigLam\) on Swiss-Prot.

On one reference block the uncut run orders subjects by \((e,-S,\mathrm{oid})\).
Over \CmpPairs{} adjacent subject pairs in a pinned search, that double key has \CmpDoubleV{} order violations.
The same pairs with the printed E-value as the first key have \CmpPrintedV{} violations, each inside one printed bin.
The double is the key the insert uses. The printed E-value is not.

The release-order alignment in Section~\ref{sec:problem} is the sort of block the insert has to place.
The older alignment is \OrdOldBits{} bits over query \OrdOldQb--\OrdOldQe, and the newer release-order alignment is \OrdNewBits{} bits over query \OrdNewQb--\OrdNewQe.
Those two blocks are not the same bytes, and append order keeps the \OrdOldBits{}-bit block for that triple.
Under the publish rule the subject is either outside \(T\), in which case the old bytes are copied, or inside \(T\), in which case the discovery search at \(L^{*}\) supplies the block and the key \((e,-S,\mathrm{oid})\) chooses the slot.
The printed bit score is not that key.
Two subjects can share a printed E-value and a printed bit score and still have different doubles, which is the third of the classes just counted, and the insert would put them in the wrong order if it trusted the print.
The check on \CmpPairs{} pairs is the reason the sidecar stores the double.
Of those adjacent pairs, \CmpCi{} have different printed E-values, \CmpCii{} agree on every argument of \(f\), and \CmpCiii{} agree in print while some argument of \(f\) differs.
The stored double resolves that third class. A Python transcription of \(f\) is not used.

One case does no search.
If a query is outside \(G^{*}\) and none of its old subjects lie in \(T\), and discovery prints no block for that query, nothing is removed and nothing is inserted.
The published lines are the original lines.
An unchanged release is that case for every query: \(T\) is empty, discovery is empty, and the file is copied.

Every registered search reads the whole query file.
A tie that would search a subset of the queries is not searched.
The process records the subset size and exits.
The rule removes a dependence that a partial query file would introduce, and it is part of the command the theorem assumes.

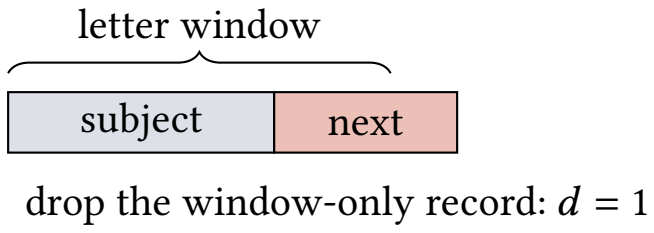
\begin{figure}[t]
\centering
\begin{tikzpicture}[x=0.55cm,y=0.5cm,font=\small]
  \draw[fill=HaloNavy!15] (0,0) rectangle (3.2,0.8);
  \node at (1.6,0.4) {subject};
  \draw[fill=HaloCoral!35] (3.2,0) rectangle (5.4,0.8);
  \node at (4.3,0.4) {next};
  \draw[decorate,decoration={brace,amplitude=4pt}] (0,1.05) -- (4.6,1.05);
  \node at (2.3,1.7) {letter window};
  \node[anchor=west] at (0,-0.7) {drop the window-only record: $d=\VtwoWitnessDrop$};
\end{tikzpicture}
\Description{The letter window of an unchanged subject reaches the next record, and dropping that record changes the hit file.}
\caption{The witness.
The letter window of an unchanged subject reaches the next record.
Publishing the subject and dropping that next record changes the hit file.
The registered witness has distance \(\VtwoWitnessDrop\) on that drop, and distance \(\VtwoD\) when the next record is kept.}
\label{fig:witness}
\end{figure}

A window-only record is a record that enters \(T\) only because it sits inside the letter window of a real edit.
Dropping it, and keeping the old block of the edited subject, does not preserve the file.
The construction uses three exact \WitSeed{}-mers on diagonals \(0\), \(1\), and \(2\), joined by two subject insertions of one letter.
The shape is \texttt{111101110111}. The columns where the shape is \(1\) are the letters \texttt{AILVSAILVS}, \texttt{KRQESTKRQE}, and \texttt{VSLIATVSLI}, copied into the query and the subject. The two columns where the shape is \(0\) are \texttt{A} against \texttt{C}.
The subject insertions are \texttt{W}.
On the right edge the query is those three segments, then \texttt{C}, then the flank \texttt{FMHKPQRSTVWYACDE}, and the neighbor is that flank.
On the left edge the query is the flank, then \texttt{C}, then the three segments, and the neighbor is the same flank.
The query is \WitQLen{} letters, so the stage-2 cutoff is the short-query threshold, \WitCutBits{} bits, raw score \WitCutRaw.
The gap costs are open \WitGapOpen{} and extend \WitGapExt{}, the BLOSUM62 pair.
On the right edge the three on-subject windows are \WitUA, \WitUB, and \WitUC, all below the short-query cutoff, and the last seed's window is \WitUNeigh{} once the successor is present.
The gapped alignment of that subject is then raw score \WitRawR.
Without the successor, and with the successor deleted, the subject has no block.
On the left edge the first seed's window clears the cutoff only with the predecessor, and the gapped raw score is \WitRawL.
Without the predecessor the subject has no block.
The registered witness runs both edges.
With the neighbor kept, the published file matches the uncut file, \(d=\VtwoD\), ordered.
With the neighbor dropped, the distance is \(\VtwoWitnessDrop\) and the files are not ordered.
Figure~\ref{fig:witness} is the window that reaches the next record.
The real Swiss-Prot drop-window comparison is not this witness.

\section{Evaluation}
\label{sec:eval}

\(T_E\) and W1 are the two Swiss-Prot query workloads.
A Swiss-Prot workload uses \(\RSwiss\) repetitions, and the UniRef50 sample uses \(\REight\).
Each repetition builds its own database.
The stock cost \(C_{\mathrm{stock}}\) is the CPU time to build the append-order reference and search it.
The update cost \(C_{\mathrm{update}}\) is the CPU time of seven phases: that same build, selection, the discovery database, the discovery search, the fallback, the insert, and bookkeeping.
Bootstrap is reported and is not in the ratio.
\[
R_2=\frac{\operatorname{median}_r C_{\mathrm{stock}}(r)}{\operatorname{median}_r C_{\mathrm{update}}(r)}.
\]
The reference beside \(R_2\) is the stock search of \(\pi_{\mathrm{app}}(E_1)\) at \(L^{*}=\Lstar\).
The median of five is the middle value after sorting.
A workload passes when every repetition has distance \(d=\VtwoD\) and the files are ordered, and \(R_2\ge\PassRtwo\).
The wall ratio uses the same phases and the same median, and it does not decide the pass.
A phase whose wall time exceeds \(\StallMul\) times its CPU time plus \(\StallSlack\) seconds is marked, and the mark drops no repetition.
A search of a query subset exits before DIAMOND runs, and that exit does not enter \(R_2\).
Ordered equality is byte equality, including the final newline.
The controls are scored after the clocks that enter the ratio have stopped.

On Swiss-Prot attempt 2, every repetition on both workloads has \(d=\VtwoD\) and is ordered, and both pass.
\(R_2\) is \(\VtwoRte\) on \(T_E\) and \(\VtwoRw\) on W1.
Table~\ref{tab:controls} records one control for each assumption the ratio depends on.
Keeping the old file, sorting by score, sorting by the printed E-value, using the release's own letter count, and using the release's own order each fail ordered equality.
The real-pair drop matched on these two releases and is not the witness.
The witness, built from three seeds, fails at distance \(\VtwoWitnessDrop\).
Release order leaves distance \(\VtwoD\) and fails ordered equality.
The distance says the bytes differ and does not say which field moved.

Table~\ref{tab:setup} is that setup.
\begin{table}[t]
\caption{Setup for the registered runs.
Query counts and the sample sizes are the files that were searched. Swiss-Prot sizes are the release.}
\label{tab:setup}
\small
\begin{tabular}{@{}ll@{}}
\toprule
Item & Recorded value \\
\midrule
Nodes & \texttt{epyc-7513}, \NodeCores{} cores, \NodeMem{} MB \\
DIAMOND & \DiamondVer, commit \texttt{6dc57174} \\
Command & \(\theta^{*}_{\mathrm{nr}}\), \texttt{--dbsize} \(L^{*}=\Lstar\) \\
\(T_E\) queries & \NqTe \\
W1 queries & \NqW \\
Swiss-Prot \(n\), \(L\) & \Nnext, \Lnext \\
Sample \(n\), \(L\) & \SiiiSampleN, \SiiiSampleL \\
Timed files & memory-backed node-local storage \\
\bottomrule
\end{tabular}
\end{table}

\subsection{Exactness}

\begin{table*}[t]
\caption{Controls on Swiss-Prot attempt 2.
The five that must fail ordered equality do fail it.
The real-pair drop-window is recorded and is not the required control.
Distances are \(T_E\) then W1.}
\label{tab:controls}
\small
\begin{tabular}{@{}llll@{}}
\toprule
Control & What it changes & Required & Observed \\
\midrule
keep-old & publishes the old file & not ordered & \(d=\CtlKeepTe\), \(d=\CtlKeepW\), not ordered \\
score-only & orders by raw score alone & not ordered & \(d=\VtwoD\), not ordered \\
printed key & uses the printed E-value as the key & not ordered & \(d=\VtwoD\), not ordered \\
release \(L\) & pins the letter count of the release & not ordered & \(d=\CtlRelTe\), \(d=\CtlRelW\), not ordered \\
release order & searches the release's own order & not ordered & \(d=\VtwoD\), not ordered \\
drop-window, real pair & drops window-only records on the real pair & not the witness & \(d=\VtwoD\), ordered \\
witness drop & drops the constructed neighbor & not ordered & \(d=\VtwoWitnessDrop\), not ordered \\
\bottomrule
\end{tabular}
\end{table*}
The witness of Section~\ref{sec:second} has distance \(\VtwoWitnessDrop\) on the drop and distance \(\VtwoD\) when the neighbor is kept.
A separate reprint, not part of either cost, checks the published E-value column against the campaign binary's print of the same double.
That column matches on \ReprintTe{} lines of \(T_E\) and on \ReprintW{} lines of W1.
The check uses the campaign binary and does not enter \(R_2\).

\subsection{Speed}

\begin{figure*}[t]
\centering
\includegraphics{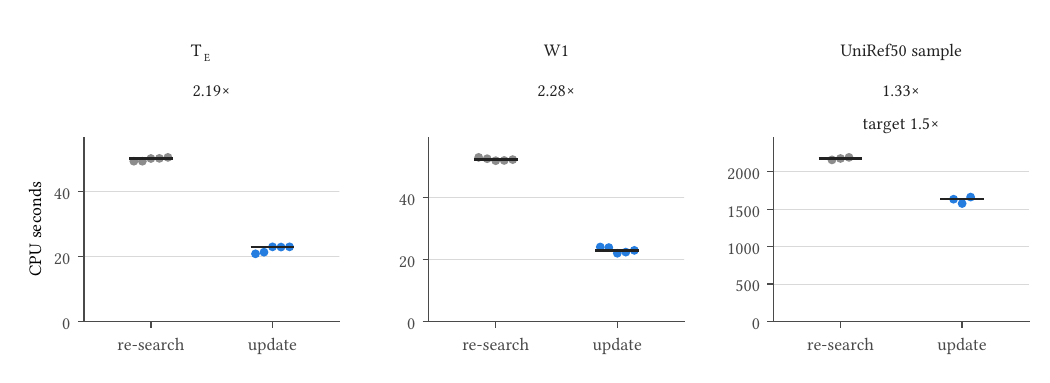}
\Description{Three panels of CPU seconds. Each dot is one repetition of the full re-search or the update. A short bar is the median. The ratio is printed above each panel.}
\caption{On Swiss-Prot the update uses about half the CPU time; on the sample the saving is smaller than the target.
Each dot is one repetition, and the short bar is the median.
The number above a panel is re-search CPU time divided by update CPU time.
The repetitions are Table~\ref{tab:swisscpu} and Table~\ref{tab:e8}.}
\label{fig:speed}
\end{figure*}

\begin{figure}[t]
\centering
\includegraphics{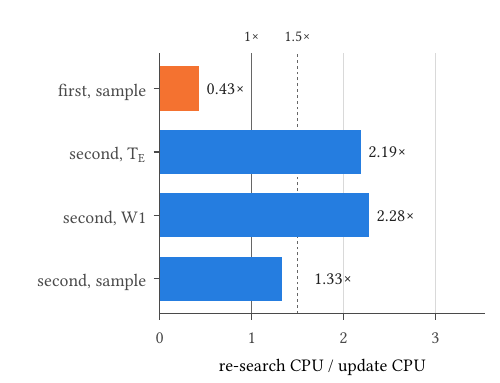}
\Description{Horizontal bars of the CPU ratio for the first design on the sample and the second design on both Swiss-Prot workloads and the sample. Reference lines at 1 and 1.5.}
\caption{The first design is slower than re-searching, and the second is faster on Swiss-Prot without clearing the sample target.
Each bar is re-search CPU time divided by update CPU time.
The lines are \(1\times\) and the \(\PassRtwo\times\) target.}
\label{fig:designs}
\end{figure}
Figure~\ref{fig:designs} puts the four ratios on one scale.

Figure~\ref{fig:speed} is every repetition.
The Swiss-Prot repetitions are Table~\ref{tab:swisscpu}.
Both Swiss-Prot workloads pass.
The wall ratios are \(\VtwoRteWall\) and \(\VtwoRwWall\), and they do not decide the pass.

On every repetition the stock search is the largest stock phase.
The phase seconds are Table~\ref{tab:swissphases}.
The update still builds a database, and it replaces that search.
Selection is the next largest update phase on both workloads.
Discovery, the fallback, the insert, and bookkeeping are each smaller than selection.
The jobs were allocated \Nthreads{} cores, and the command asks DIAMOND for \Nthreads{} threads.

Attempt 1 on the same pair did not finish: one update did not return, the comparisons were not run, and it has no \(R_2\).

\subsection{The sample}
\label{sec:sample}

\UniRefSlot{}

\begin{figure*}[t]
\centering
\includegraphics{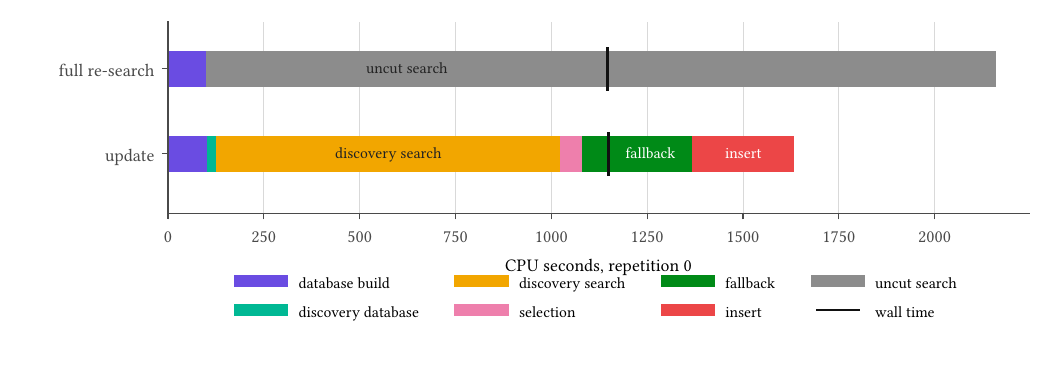}
\Description{Stacked horizontal bars of CPU seconds by phase for the full re-search and the update on sample repetition 0. A tick marks each bar's wall time.}
\caption{On the sample the re-search spends its CPU time in the uncut search, and the update spends it in discovery, fallback, and insert.
Bars are CPU seconds for repetition 0, and the tick is wall time.
Bookkeeping is included in the insert.
The seconds are Table~\ref{tab:e8phases}.}
\label{fig:time}
\end{figure*}
Figure~\ref{fig:time} is where those seconds go.
The sample phases are Table~\ref{tab:e8phases}.

The sample repetitions are Table~\ref{tab:e8}.
On the medians, stock CPU time is \EeightStockCw{} times stock wall time, \EeightScoSec{} seconds against \EeightSwoSec, and update CPU time is \EeightUpdateCw{} times update wall time, \EeightUczSec{} seconds against \EeightUwzSec.
The allocation is \Nthreads{} cores.
On repetition 0 the discovery search is \EeightDiSec{} CPU seconds and \EeightDiwSec{} wall seconds, and the discovery database build has CPU time \EeightUMdz{} against wall time \EeightUMdwz.
Selection, the fallback, the insert, and bookkeeping on that repetition each have a wall time within 2 seconds of the CPU time.
The median wall ratio is \(\EeightRwall\).
These are the clocks for that repetition and for the medians.
They do not name a cause inside the binary.

Both the full re-search and the update build a database of the new reference.
On repetition 0 of the sample that build is \EeightMbSec{} seconds of a \EeightSzeroSec{}-second re-search and \EeightUMbSec{} seconds of a \EeightUczSec{}-second update.
On repetition 0 of Swiss-Prot \(T_E\) it is \TeMbZSec{} seconds of a \TeSzeroSec{}-second re-search and \TeUMbZSec{} seconds of a \TeUzeroSec{}-second update.
On W1 it is \WMbZSec{} seconds of a \WSzeroSec{}-second re-search and \WUMbZSec{} seconds of a \WUzeroSec{}-second update.
The update also builds the discovery database, \EeightMdSec{} seconds on that sample repetition.
The old database is a database of the previous reference.
The search being matched is a search of the new one, and the binary is unmodified, so the measured procedure builds the new database with DIAMOND's own build rather than pointing the search at the previous file.
The records do not include a run that extends an existing DIAMOND database in place.

On this sample, keep-old has distance \(\EeightKeepD\) and is not ordered, which is the required failure.
Drop-window has distance \(\EeightDropD\) and is not ordered, so the prediction that its distance is positive holds.
Score-only and the printed key have distance \(\VtwoD\) and are not ordered, which is the required failure.
Release \(L\) has distance \(\EeightRelL\) and is not ordered.
Release order has distance \(\EeightRelO\) and is not ordered.
All six controls ran on Swiss-Prot.
The first controls job was stopped because a descriptive count scaled as queries times lines, and the verdicts do not use that count.

\begin{figure*}[t]
\centering
\includegraphics{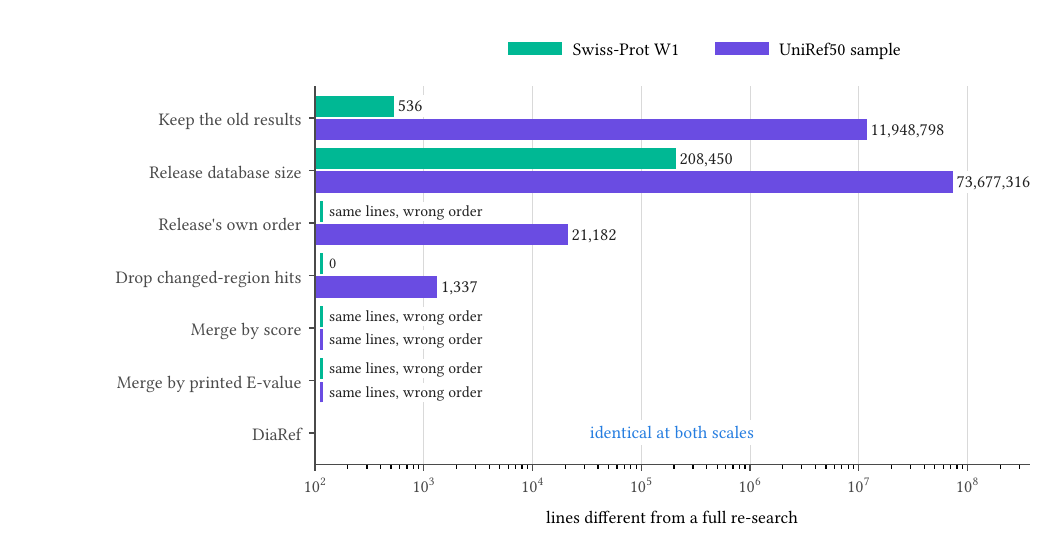}
\Description{Horizontal log-scale bars of line differences for each shortcut, Swiss-Prot W1 and the UniRef50 sample. Zero differences are markers. DiaRef is identical at both scales.}
\caption{The two largest shortcuts move millions of lines, and several that keep every line still do not match the order.
Each bar is the line difference from a full re-search.
A marker is a difference of zero.
The cells are Table~\ref{tab:shortcuts}.}
\label{fig:shortcuts}
\end{figure*}

\subsection{How the evaluation was run}

The pass rule, the pairs, and the controls were written down before any registered run.
Amendments then changed the procedure and not the rule.
Am1 requires a separate directory and job id for every repetition, and a clone id on the witness.
Am2 refuses the chain check under the registered token.
Am3 records the query-file digest and exits before a search of a query subset.
Am4 records a wall ratio beside the CPU ratio and places the timed files on node-local storage.
Am5 deletes a finished repetition's local files before the next timer.
Am6 counts memory-backed files in the request; the sample run at \EeightReqEarly{} MB was killed before a ledger.
Am7 adds a probe that keeps no clocks; the sample run at \EeightReqMid{} MB was killed before a ledger.
Am8 sets the request from the probe peak, \EeightReq{} MB.
Am9 runs the controls without a timer; that job was cancelled after keep-old.
Am10 drops the descriptive count from the verdict; the five remaining controls then ran.
Swiss-Prot attempt 1 did not finish and has no ratio.
The sample ratio is below \PassRtwo{}.
The query-neighbor cause is not located.
Table~\ref{tab:attempts} lists every registered attempt.

\begin{table}[t]
\caption{Every registered attempt.
The completed sample run is exact and ordered and is not a pass.
Its ratio is Figure~\ref{fig:speed}.}
\label{tab:attempts}
\small
\begin{tabular}{@{}p{0.22\linewidth}p{0.38\linewidth}p{0.28\linewidth}@{}}
\toprule
Attempt & What changed & Outcome \\
\midrule
Swiss 1 & timed files on the shared tree & incomplete; no \(R_2\); cause class not found \\
Swiss 2 & one allocation; timed files on node-local storage & pass, Figure~\ref{fig:speed} \\
Sample, same package & submit only if the factor-2 margin holds & not submitted \\
Sample, eviction & delete a finished repetition before the next timer & killed before a ledger \\
Sample, memory request & the request counts the memory-backed files & killed before a ledger \\
Probe & bootstrap and one update; no record kept & not a registered result \\
Sample, recorded run & three repetitions; files in node-local RAM & exact and ordered; not a pass \\
\bottomrule
\end{tabular}
\end{table}

\section{Limits}
\label{sec:limits}

The result is one command, \(\theta^{*}_{\mathrm{nr}}\), at one pin \(L^{*}=\Lstar\), on one order \(\pi_{\mathrm{app}}\).
Those conditions are the assumptions A1 and A2, not a restriction added after the measurement.

The order is a condition on the file the user builds.
Retained records stay in the previous order, and new accessions are appended.
Release order is the failure mode of the first design: under that order the searched window holds nearly the whole release, as Section~\ref{sec:first} records.

A hit can depend on the next query in the query file.
The recorded example is query \texttt{NP\_001307331.1}, against subject \texttt{UniRef50\_A0ABM1Y0E4}.
Table~\ref{tab:arms} is the eight files that were searched.
The block is present in every file that contains the successor, including the shuffled neighbors of the same composition, and it is absent for the query alone, for the predecessor without the successor, and for unrelated proteins of the same lengths.
The repeated triple, including the run with one thread, prints the same line.
The stage inside DIAMOND that reads the successor is not located.
DiaRef treats the binary as a black box and does not try to name that stage.
It handles the dependence by searching the whole query file, so a query is not scored apart from the successor that can change its block.
The dependence is observed and not explained.

\begin{table}[t]
\caption{Eight files for one query and one subject, from the neighbor note.
The block is absent or present at the recorded bit score.}
\label{tab:arms}
\small
\begin{tabular}{@{}ll@{}}
\toprule
File & Block \\
\midrule
query alone & absent \\
predecessor, query, successor & \NbBits \\
predecessor, query & absent \\
query, successor & \NbBits \\
query, successor, predecessor & \NbBits \\
unrelated proteins of the same lengths & absent \\
shuffled neighbors, same composition & \NbBits \\
the triple twice, and once with one thread & \NbBits, the same line \\
\bottomrule
\end{tabular}
\end{table}

A user meets the theorem by doing all of the following.
The command is \(\theta^{*}_{\mathrm{nr}}\) with \texttt{--dbsize} \(L^{*}=\Lstar\), ranking off, and no target cap.
The binary is one that was not built with frequency masking.
The reference file is \(\pi_{\mathrm{app}}\): retained records stay in the previous order, and new accessions are appended.
The old hit file was itself produced at that same \(L^{*}\).
The search reads the whole query file.
A user who changes the block size, turns ranking on, sorts the release by accession, or asks for the release's own letter count is outside the theorem.

The timed files of the second design were held in node-local RAM.
The sample was not submitted while twice the estimated file peak exceeded free space.
A request of \(\EeightReqEarly\) MB was killed before a ledger, and so was a request of \(\EeightReqMid\) MB.
A probe at \(\EeightProbeMb\) MB finished and kept no phase clock.
The recorded run requested \(\EeightReq\) MB.
Its update peak is \(\EeightUpdatePeak\) bytes, and the stock search on repetition 0 left the cgroup at \(\EeightStockPeak\) bytes.

\section{Related work}
\label{sec:related}

\begin{table*}[t]
\caption{What each neighboring method recomputes, and what it guarantees.
Each cell is a statement in that paper or in the tool documentation.}
\label{tab:related}
\small
\setlength{\tabcolsep}{3pt}
\begin{tabular}{@{}p{0.16\linewidth}p{0.2\linewidth}p{0.22\linewidth}p{0.2\linewidth}p{0.16\linewidth}@{}}
\toprule
Method & Binary & Guarantee & Recomputed & Evaluation \\
\midrule
\sys{} & unmodified DIAMOND & ordered bytes & discovery window, then insert & Swiss-Prot, Section~\ref{sec:eval} \\
iBLAST & extended BLAST, Python calls BLAST+ & same hits and E-values, plus extra hits & added sequences, then rescaled E-values and a merge & \texttt{nt} and \texttt{nr}, \(2.93\times\) to \(4.98\times\), and \(3.1\times\) \\
iSeqSearch & Python calls the three tools & E-value correlation and overlap & the new batch, then a merge & SCOPe Astral, \(10\) batches \\
Top-\(k\) views & not an aligner & a top-\(k\) view & a refill of the base table & amortized updates, no sequence database \\
DIAMOND docs & the DIAMOND binary & block size changes bytes; no update guarantee & not an update & not stated \\
\texttt{clusterupdate} & the \texttt{mmseqs} binary & a clustering; search hits not stated & new and deleted sequences & \(19{,}000\) kept after dropping \(1{,}000\); no speedup \\
BLAST+ & a download script & not stated for hits & volumes with a new timestamp & not stated \\
\bottomrule
\end{tabular}
\end{table*}

Halos, database-size pins, top-\(k\) maintenance, and pin-and-replay already have owners.
The object here is ordered-byte equality with one uncut DIAMOND run, or a refusal when the command leaves the contract.

iBLAST searches the newly added part of an NCBI BLAST database and recomputes E-values for the new length~\cite{iblast}.
Its fidelity study reports the same hits, in the same order, with a matching E-value, and it also reports higher-scoring hits that command-line BLAST misses under \texttt{max\_target\_seqs}.
The implementation is Python around an extended BLAST code, and the search calls are BLAST+ programs.
\sys{} publishes ordered bytes for a DIAMOND command that may also lose records.
A rescaled E-value does not place a new block among blocks copied from the old file.

iSeqSearch calls BLAST, MMseqs2, or DIAMOND and merges the new batch in Python~\cite{iseqsearch}.
On overlapping hits the Pearson correlation of E-values is \(0.97\) for its BLAST pair and \(1.0\) for its MMseqs2 and DIAMOND pairs, and more than \(90\%\) of the full-search hits appear in the incremental hits.
The incremental runs also return additional hits, with larger E-values.
The paper does not report ordered-byte equality.
No timing against iBLAST or iSeqSearch is reported here.
The Swiss-Prot ratios in Section~\ref{sec:eval} compare \sys{} with a fresh DIAMOND search of \(\pi_{\mathrm{app}}(E_1)\).

mpiBLAST splits a formatted database and collates NCBI BLAST output~\cite{mpiblast}.
ScalaBLAST shares one database view so the E-value sees one length~\cite{scalablast,scalablast2}.
Both establish segmented BLAST for the NCBI library.
They do not publish an incremental DIAMOND file.

DIAMOND's own documentation says that a different block size does not produce completely identical results, and it describes no command that updates a search after the reference grows or shrinks.
Its multiprocessing mode can resume unfinished packages of one job.
That resume is not a later release.
MMseqs2 \texttt{clusterupdate} adds and removes sequences in a clustering and does not state a search-hit update.
BLAST+ states that an incremental database update is not available, and \texttt{update\_blastdb.pl} downloads volumes whose timestamp changed.

Yi, Yu, Yang, Xia, and Chen show that a materialized top-\(k\) view needs a larger prefix, or a refill, after updates~\cite{yi2003}.
That is the prior against treating a ranking cap as an exact incremental rule.
The admitted command turns the cap off.

Ghost cells already copy a border, compute locally, and keep the owned interior~\cite{ding2001,kjolstad2010}.
The window in Figure~\ref{fig:witness} is that border for one aligner.
The witness says the border cannot be omitted.
Table~\ref{tab:related} is that comparison.

Terranova and Zhang pin the database size and replay candidates for entry-local tools, and they refuse DIAMOND in the settings they tested~\cite{tare}.
The pin, the replay, and that refusal stay with that paper.
This paper takes one refused command, fixes the letter total and the order, and publishes the uncut file by a keep-order insert.

\section{Conclusion}
\label{sec:conclusion}

Anyone keeping DIAMOND results across releases should treat the old file as stale and should not recompute E-values at the new release's own size: on the UniRef50 sample those two shortcuts change millions of lines (Figure~\ref{fig:shortcuts}).
Subtler shortcuts fail as well.
Merging new hits by score, or by the E-value printed in the old file, keeps every line but not the order a fresh search prints, and dropping hits that touch only the changed region was harmless on Swiss-Prot but not on the sample.
Exactness is not a by-product of incremental search; it has to be designed in.

Exact incremental search with an unmodified DIAMOND binary works when three conditions hold.
The reference keeps old records in place and appends new ones.
Every search uses one fixed database size, \(L^{*}=\Lstar\), for the E-value.
New hits are inserted without reordering the hits that stayed, by the key the full search uses.
The search reads the whole query file.
A query's successor can change a hit.
That dependence is observed, the stage is not located, and the method does not search a query apart from the rest of the file.

On Swiss-Prot the saving is CPU time: a full re-search takes \VtwoRteShort{} to \VtwoRwShort{} times the update's.
On the UniRef50 sample the update uses about a quarter less CPU time, the wall-clock ratio is \EeightRwall{}, and it uses more memory.
The phase clocks show where that time goes: the discovery search, the database build both sides pay, and the single-threaded phases.
Whether an exact design with an unmodified binary can shorten those is the open question this work leaves.

\FloatBarrier

\FloatBarrier
\appendix
\FloatBarrier
\section{Proof of Theorem~\ref{thm:exact}}
\label{app:proof}

Fix a query \(q\).
Write \(\mathrm{Out}^{*}\) for the uncut search of the whole query file against \(\pi_{\mathrm{app}}(E_1)\) at \(L^{*}\), under A1 and A2.
The old file that publication copies from is a search of that same whole query file at the same \(L^{*}\) on \(\pi_{\mathrm{app}}(E_0)\).
A file from any other pin is refused.

\paragraph{The key.}
DIAMOND orders the subjects of one query by the comparator
\[
(e,\ -S,\ \mathrm{oid}),
\]
smaller \(e\), then larger raw score \(S\), then smaller subject index.
On one reference block the third component is \texttt{target\_block\_id}.
When the database has more than one block, the join heap uses the same three components with \texttt{target\_oid} in the third place.
For a database written in \(\pi_{\mathrm{app}}\) order, that oid is the position in \(\pi_{\mathrm{app}}\).
The E-value is the value DIAMOND computes before traceback,
\[
e=f(S,|q|,|s|,L^{*})=\operatorname{area}(S,|q|,|s|)\,K e^{-\lambda S}\,\frac{L^{*}}{|s|},
\]
which is the source formula at matrix scale \(1\) with the symmetrize flag off.
Scale \(1\) is the default, and \(\theta^{*}_{\mathrm{nr}}\) does not set the flag, so the last denominator is \(|s|\) rather than \(|q|\).
\(K\), \(\lambda\), and the finite-size coefficients inside \(\operatorname{area}\) come from the matrix and the gap costs.
They are not read from the database.
The arguments of \(f\) are \(S\), \(|q|\), \(|s|\), and \(L^{*}\).
No argument reads a residue outside this subject.
Composition statistics at the admitted setting are computed from the query alone, and the integer \(S\) already includes that correction.

\paragraph{The key is total.}
Distinct subjects have distinct indexes, so two subjects cannot share all three components.
\texttt{std::sort} is not stable, and a total key leaves it nothing to reorder.
If a new key equals a kept key on all three components, A4 replaces the query by the uncut search.
Two different subjects cannot produce that equality.
Inside one subject the lines stay in the order the block already has, because the block is copied.
The unprinted diagonal that breaks raw-score ties inside a subject is inside those bytes, so publication does not recompute it.

\paragraph{Unchanged blocks keep their bytes.}
Take \(s\notin T\) and \(q\notin G^{*}\).
A sequence change would have put \(s\) in \(W^{\mathrm{seq}}\) and therefore in \(T\), so the subject sequence is the sequence already searched.
The letters in the \((\RhoEb,\RhoEa)\) window are the same records in the same order, because \(\pi_{\mathrm{app}}\) does not reorder retained records and a letter change would have put \(s\) in the window.
Both searches read the whole query file, so a successor of \(q\) is present on both sides.
A1 uses the same \(L^{*}\).
The twelve published fields are then the fields already printed.
\begin{enumerate}
\item \texttt{qseqid} is the query's first token, and the query is outside \(G^{*}\).
\item \texttt{sseqid} is the subject title cut at the first whitespace. Text after that whitespace is not printed, and the token is unchanged.
\item \texttt{pident}, \texttt{length}, \texttt{mismatch}, \texttt{gapopen}, \texttt{qstart}, \texttt{qend}, \texttt{sstart}, and \texttt{send} are the alignment of this query with this subject. Hard masking runs on that subject's own buffer. The ungapped window that can see past the subject stops at \RhoEa{} letters, which is inside the unchanged window.
\item \texttt{bitscore} is a strictly increasing function of the integer raw score at matrix scale \(1\).
\item \texttt{evalue} is \(f\) at the same \(L^{*}\). The sequence count does not enter this protein formula.
\end{enumerate}
Ranking is off, so another target's score does not drop this hit, and the target cap is unlimited.
The block is copied, not rewritten.
Among two such subjects, \(\pi_{\mathrm{app}}\) preserves order, so their relative position in \((e,-S,\mathrm{oid})\) is the position already printed.
The publisher checks that the kept keys are nondecreasing and, if they are not, takes the A4 branch.

\paragraph{Inserted blocks land where the uncut run puts them.}
A subject \(s\in W^{\mathrm{seq}}\) is deleted from the old block list.
Discovery searched \(W^{\mathrm{seq}}\cup H\) under A1.
The discovery database is that subset in \(\pi_{\mathrm{app}}\) order, and the block kept for \(s\) is the block whose subject is \(s\).
Under the window condition above, that block is the block \(\mathrm{Out}^{*}\) prints for \(s\), because the uncut run reads the same query file, the same pin, and the same letters in the \((\RhoEb,\RhoEa)\) window.
The new block's key is the key the uncut run uses.
It is written immediately before the first kept block with a strictly greater key, or at the end when no kept key is greater.
The kept blocks are already in the uncut order, by the check in the previous paragraph.
The place before the first greater key is therefore the place \(\mathrm{Out}^{*}\) gives that subject.
A subject that is only in the halo, and not in \(W^{\mathrm{seq}}\), is not in \(T\).
Its old block stays, and discovery does not supply a replacement.

\paragraph{The empty edit.}
If \(T\) meets none of the old subjects of \(q\) and discovery prints no block, the delete set and the insert set are empty.
The bytes are the old bytes, and no search runs.
An unchanged release is that case for every query.
The registered runs are not an unchanged release: records are added and removed, and the insert has work to do.
The empty case is still part of the theorem, because a query whose own hits do not meet \(T\) must not be searched, and the Swiss-Prot controls include keep-old precisely so that copying everything is visible as a failure when the release did change.

The two A4 cases, a query in \(G^{*}\) and a query whose keys are refused, are the uncut search by construction.
In every remaining case the copied blocks and the inserted blocks are the blocks of \(\mathrm{Out}^{*}\), in the order of \(\mathrm{Out}^{*}\).
\subsection*{Printed keys and the double}
A comparison of a kept block and a new block falls in one of three classes, and the insert has to get all three right.
If the printed E-values differ, the order of the prints is the order of the doubles, because a positive value never prints as \texttt{0.0} and the breakpoints of the campaign print increase with the value.
If every argument of \(f\) agrees, the doubles are equal and the raw score, then the oid, decides.
If the prints agree and some argument differs, the doubles may differ inside one printed bin.
The printed columns do not say which.
On the pinned search used for the comparator check, those three classes number \CmpCi, \CmpCii, and \CmpCiii.
The \CmpPrintedV{} printed-key violations all sit in the third class.
The sidecar's double is the value DIAMOND computed, not a Python transcription of \(f\).
Equal doubles fall through to \(S\) and then to the oid, which is the case the totality argument already covers.

\subsection*{Each assumption against a control}
The Swiss-Prot controls are the ways the equality fails when an assumption is dropped, and they are scored on the same pair as the pass.
Dropping A1 and using the release letter count is the release-\(L\) control. The files differ by \CtlRelTe{} lines on \(T_E\) and \CtlRelW{} lines on W1, and neither is ordered.
Dropping A2 and searching the release's own order, still at \(L^{*}\), leaves distance \(\VtwoD\) and fails ordered equality on both workloads.
The distance says the bytes differ. It does not locate the field that moved.
Dropping A3 and sorting by the raw score alone, or by the printed E-value, also fails ordered equality at distance \(\VtwoD\).
The comparator check says why: \CmpPrintedV{} adjacent pairs are ordered by the double and not by the print.
Dropping the copy and publishing the old file is keep-old. The distances are \CtlKeepTe{} and \CtlKeepW.
Dropping the window-only neighbor on the constructed pair is the witness. The distance is \VtwoWitnessDrop, and the files are not ordered.
The same drop on the real Swiss-Prot pair matched, and the registration does not use that match as the witness.
A4 is the whole-query rule. The eight-arm table is why a subset is refused: the recorded query has a block with its successor and no block alone.
The theorem does not explain that dependence. It requires the successor to be present on both sides, which a search of the whole query file does, and a search of a subset does not.

That is Theorem~\ref{thm:exact}.

\FloatBarrier
\section{Pre-registration and review}
\label{app:prereg}

The Swiss-Prot runs were registered before they were read.
The pass rule is the one in Section~\ref{sec:eval}: \(\RSwiss\) repetitions, \(d=\VtwoD\), ordered equality, and \(R_2\ge\PassRtwo\).
The wall ratio is written beside \(R_2\) and is not part of the pass.
Controls that must fail ordered equality are keep-old, score-only, the printed key, the release letter count, and release order.
The witness must match when the neighbor is kept and must fail when the window-only record is dropped.
Each stage records the clone head, the clone tree, the binary hash, and the query-file digest.
The inputs are copied into the node-local directory and hash-checked before the repetition ledger starts.
The published file and the ledger are copied back and hash-checked after the ledger closes.
Databases are not copied back.
The timed phase blocks themselves are the same blocks the Swiss-Prot pass ran.
Later amendments change what happens before the first timer and after the ledger closes.
The first registered attempt left its timed files on the shared tree. One update did not return, the comparisons were not run, and the cause class was not found, so the attempt stands incomplete and was not rerun.
The amendment that followed moves those files onto the node-local memory-backed filesystem and runs the whole workload in one allocation.
That is the Swiss-Prot pass.
The sample was not submitted under that package, because the factor-of-two free-space margin was not met.
The next amendment deletes a finished repetition's local directory before the next timer starts. The sample attempt under it was killed before a ledger was written.
The amendment after that counts the memory-backed files in the memory request. The sample attempt under it was also killed before a ledger was written.
The probe amendment runs bootstrap and one update, writes no record, and is not a registered result.
The sample ratio and the repetition table are in the evaluation.
The appendix does not recompute them.
The comparison refuses a stage whose recorded head, tree, binary hash, or query digest differs from the comparison process, and it refuses a repeated job identity.
Before any registered submission, a preflight on the frozen clone must refuse five cases: the wrong \(L^{*}\), a sidecar digest mismatch, a \(\pi\) violation, stages from different clones, and a memory request that is not the registered request.
It must also show the witness with the neighbor kept at distance \(\VtwoD\), and the witness drop failing.
Later preflights add refusals for a duplicated directory, a missing repetition, a comparison identity from another clone, a witness record with no clone id, a missing query digest, and a forced subset under the registered token.
Each of those must refuse, and none of them is a repetition.
A memory kill is not resubmitted.
Attempt 1 did not finish and was not rerun. Its cause class is not found.
The sample outcome is the evaluation, including the shortcuts in Table~\ref{tab:shortcuts}.

The reviews were written by readers who did not write the package they reviewed.
The design review records blocking total \RevZero.
The first package review records \RevPkg.
The amendment reviews record \RevAone{} and then \RevAtwo.
From the amendment that pins the query digest and the whole-query rule onward, each package review records \RevZero, the result review records \RevZero, and the attempt-1 review records \RevZero.
A later attempt was not started from a review that still recorded a blocking defect.

\FloatBarrier
\section{Recorded values}
\label{app:values}

The figures in the body are drawn from these tables.

\begin{table}[H]
\caption{Letter-window size under append order and under accession order.
Counts are records. \(\lambda\) is the letter fraction of the window and its halo.
\(|W|\) is the number of records in that window.
The first design's measured fraction is \(\lambda=\EvLambdaThree\).}
\label{tab:windows}
\scriptsize
\setlength{\tabcolsep}{1.5pt}
\begin{tabular}{@{}p{0.18\linewidth}p{0.20\linewidth}rrrrrr@{}}
\toprule
Pair & Order, rule & \(\lambda\) & \(|W|\) & new & sequence & \shortstack{header-\\only} & \shortstack{window-\\only} \\
\midrule
UniRef50 sample & \(\pi_{\mathrm{app}}\), identity & \EeightAppSigLam & \EeightAppSigW & \EeightNew & \EeightSeq & \EeightHead & \EeightAppSigWo \\
UniRef50 sample & \(\pi_{\mathrm{app}}\), sequence & \EeightAppSeqLam & \EeightAppSeqW & \EeightNew & \EeightSeq & \Dzero & \EeightAppSeqWo \\
UniRef50 sample & accession, sequence & \LamOne & \EeightAccW & \EeightNew & \EeightSeq & \Dzero & \EeightAccSeqWo \\
Swiss-Prot & \(\pi_{\mathrm{app}}\), sequence & \SwAppSeqLam & \SwAppSeqW & \SwNew & \SwSeq & \Dzero & \SwAppSeqWo \\
Swiss-Prot & accession, sequence & \SwAccSeqLam & \SwAccSeqW & \SwNew & \SwSeq & \Dzero & \SwAccSeqWo \\
\bottomrule
\end{tabular}
\end{table}

\begin{table}[H]
\caption{CPU seconds per repetition for Swiss-Prot attempt 2.
The median row is the one in \(R_2\).
\(R_2=\VtwoRte\) on \(T_E\) and \(R_2=\VtwoRw\) on W1.}
\label{tab:swisscpu}
\small
\begin{tabular}{@{}crrrr@{}}
\toprule
& \multicolumn{2}{c}{\(T_E\)} & \multicolumn{2}{c}{W1} \\
Rep. & stock & update & stock & update \\
\midrule
0 & \VtwoTeSzero & \VtwoTeUzero & \VtwoWSzero & \VtwoWUzero \\
1 & \VtwoTeSone & \VtwoTeUone & \VtwoWSone & \VtwoWUone \\
2 & \VtwoTeStwo & \VtwoTeUtwo & \VtwoWStwo & \VtwoWUtwo \\
3 & \VtwoTeSthree & \VtwoTeUthree & \VtwoWSthree & \VtwoWUthree \\
4 & \VtwoTeSfour & \VtwoTeUfour & \VtwoWSfour & \VtwoWUfour \\
\midrule
med. & \VtwoTeSmed & \VtwoTeUmed & \VtwoWSmed & \VtwoWUmed \\
\bottomrule
\end{tabular}
\end{table}

\begin{table}[H]
\caption{CPU seconds of each phase on Swiss-Prot attempt 2.
Stock is \texttt{makedb} of \(\pi_{\mathrm{app}}(E_1)\) plus the uncut search.
Update replaces that search by selection, a discovery database and search, fallback, insert, and bookkeeping.
Bootstrap is not in these rows and is not in \(R_2\).}
\label{tab:swissphases}
\scriptsize
\begin{tabular}{@{}lrrrrr@{}}
\toprule
\(T_E\) phase & 0 & 1 & 2 & 3 & 4 \\
\midrule
stock \texttt{makedb} & \TeMbZ & \TeMbO & \TeMbT & \TeMbH & \TeMbF \\
stock search & \TeSeZ & \TeSeO & \TeSeT & \TeSeH & \TeSeF \\
update \texttt{makedb} & \TeUMbZ & \TeUMbO & \TeUMbT & \TeUMbH & \TeUMbF \\
select & \TeUSelZ & \TeUSelO & \TeUSelT & \TeUSelH & \TeUSelF \\
discovery \texttt{makedb} & \TeUMdZ & \TeUMdO & \TeUMdT & \TeUMdH & \TeUMdF \\
discovery search & \TeUDiZ & \TeUDiO & \TeUDiT & \TeUDiH & \TeUDiF \\
fallback & \TeUFbZ & \TeUFbO & \TeUFbT & \TeUFbH & \TeUFbF \\
insert & \TeUInZ & \TeUInO & \TeUInT & \TeUInH & \TeUInF \\
book & \TeUBkZ & \TeUBkO & \TeUBkT & \TeUBkH & \TeUBkF \\
\midrule
W1 phase & 0 & 1 & 2 & 3 & 4 \\
\midrule
stock \texttt{makedb} & \WMbZ & \WMbO & \WMbT & \WMbH & \WMbF \\
stock search & \WSeZ & \WSeO & \WSeT & \WSeH & \WSeF \\
update \texttt{makedb} & \WUMbZ & \WUMbO & \WUMbT & \WUMbH & \WUMbF \\
select & \WUSelZ & \WUSelO & \WUSelT & \WUSelH & \WUSelF \\
discovery \texttt{makedb} & \WUMdZ & \WUMdO & \WUMdT & \WUMdH & \WUMdF \\
discovery search & \WUDiZ & \WUDiO & \WUDiT & \WUDiH & \WUDiF \\
fallback & \WUFbZ & \WUFbO & \WUFbT & \WUFbH & \WUFbF \\
insert & \WUInZ & \WUInO & \WUInT & \WUInH & \WUInF \\
book & \WUBkZ & \WUBkO & \WUBkT & \WUBkH & \WUBkF \\
\bottomrule
\end{tabular}
\end{table}

\begin{table}[H]
\caption{CPU seconds and wall seconds on the UniRef50 sample.
The median row is sorted index 1 of the three.
The stock search on repetition 0 left the cgroup at \(\EeightStockPeak\) bytes.
The update peak is \(\EeightUpdatePeak\) bytes.}
\label{tab:e8}
\small
\begin{tabular}{@{}lrrrr@{}}
\toprule
Rep. & stock CPU & stock wall & update CPU & update wall \\
\midrule
0 & \EeightScz & \EeightSwz & \EeightUcz & \EeightUwz \\
1 & \EeightSco & \EeightSwo & \EeightUco & \EeightUwo \\
2 & \EeightSct & \EeightSwt & \EeightUct & \EeightUwt \\
\midrule
median & \EeightSco & \EeightSwo & \EeightUcz & \EeightUwz \\
\bottomrule
\end{tabular}
\end{table}

\begin{table}[H]
\caption{CPU seconds and wall seconds on repetition 0 of the UniRef50 sample.}
\label{tab:e8phases}
\small
\begin{tabular}{@{}lrr@{}}
\toprule
Phase & CPU & Wall \\
\midrule
stock database build & \EeightMbz & \EeightMbwz \\
stock search & \EeightSez & \EeightSewz \\
update database build & \EeightUMbz & \EeightUMbwz \\
selection & \EeightUSelz & \EeightUSelwz \\
discovery database & \EeightUMdz & \EeightUMdwz \\
discovery search & \EeightDiz & \EeightDiwz \\
fallback & \EeightUFbz & \EeightUFbwz \\
insert & \EeightUInsz & \EeightUInswz \\
bookkeeping & \EeightUBkz & \EeightUBkwz \\
\bottomrule
\end{tabular}
\end{table}

\begin{table}[H]
\caption{Each shortcut a user might take instead of the registered update.
A line difference of 0 with a matching order is the only row that leaves the file unchanged.
Swiss-Prot shows no difference when records that touch only the changed region are dropped, and the sample shows \EeightDropD{} lines.}
\label{tab:shortcuts}
\small
\begin{tabular}{@{}p{0.34\linewidth}p{0.30\linewidth}p{0.28\linewidth}@{}}
\toprule
Shortcut & Swiss-Prot & UniRef50 sample \\
\midrule
Keep the old results & \CtlKeepTe{} lines, not ordered; \CtlKeepW{} lines, not ordered & \EeightKeepD{} lines, not ordered \\
Use the release's own database size & \CtlRelTe{} lines, not ordered; \CtlRelW{} lines, not ordered & \EeightRelL{} lines, not ordered \\
Use the release's own order & 0 lines, not ordered & \EeightRelO{} lines, not ordered \\
Drop records that touch only the changed region & 0 lines, order matches & \EeightDropD{} lines, not ordered \\
Merge by score & 0 lines, not ordered & 0 lines, not ordered \\
Merge by the printed E-value & 0 lines, not ordered & 0 lines, not ordered \\
\bottomrule
\end{tabular}
\end{table}

\FloatBarrier
\section{Artifact}
\label{app:artifact}

The artifact is the registered runner and the admitted command.
During development the method was called Halo Replay, and the code and records use the prefixes \texttt{halo} and \texttt{V2}.

Table~\ref{tab:records} names the record for each result.
\begin{table}[H]
\caption{Where each result in the paper is recorded.
This is the only place the paper names those paths.}
\label{tab:records}
\small
\begin{tabular}{@{}p{0.42\linewidth}p{0.5\linewidth}@{}}
\toprule
Result & Record \\
\midrule
Swiss-Prot ratios, phases, and controls & \texttt{research/\allowbreak phase3/\allowbreak V2\_RESULT.md} \\
UniRef50 sample ratios, phases, and controls & \texttt{research/\allowbreak phase3/\allowbreak V2\_RESULT.md} \\
First design on the sample & \texttt{research/\allowbreak phase2/\allowbreak S3\_Q4\_RESULT.md}, \texttt{S3\_RESULTS\_RAW.md} \\
Letter radii in DIAMOND \DiamondVer & \texttt{src/search/\allowbreak left\_most.h}, \texttt{stage2.h}, \texttt{ungapped\_align.cpp}, \texttt{ungapped\_simd.cpp} \\
Which sentence is which claim & \texttt{research/\allowbreak paper2/\allowbreak draft/\allowbreak CLAIMS.md} \\
Every number macro & \texttt{research/\allowbreak paper2/\allowbreak draft/\allowbreak numbers.tex} \\
\bottomrule
\end{tabular}
\end{table}
A repetition builds a database for \(\pi_{\mathrm{app}}(E_1)\), searches the whole query file at \(L^{*}\), and, on the update, searches only the discovery window and inserts by the key in Theorem~\ref{thm:exact}.
Ordered equality is raw bytes, including the final newline, and \(d\) counts lines present in one file and not the other.
The Swiss-Prot figure is five repetitions on two workloads.
The stock phases that enter \(R_2\) are the build of \(\pi_{\mathrm{app}}(E_1)\) and the uncut search.
The update phases are that build, selection, the discovery build, the discovery search, the fallback, the insert, and bookkeeping.
Bootstrap time is stored and excluded from \(R_2\).
A repetition that is killed before the ledger closes has no \(d\), no ordered-equality bit, and no \(R_2\), and this paper does not invent them.
The five controls and the witness are part of the comparison stage, after the clocks that enter the ratio have stopped.

\section{AI disclosure}
\label{app:ai}

Claude (Anthropic) assisted in the composition of the manuscript and in the preparation of the figures.
The authors subsequently revised the prose at length and are responsible for the final text.
The assistance did not extend to the design of the experiments, the execution of the registered runs, or the determination of the reported measurements.

\end{document}